\ifdefined\pdfoutput\pdfoutput=1\fi
\RequirePackage[T1]{fontenc}
\documentclass[journal]{IEEEtran}
\usepackage{amsmath,amssymb}
\usepackage{graphicx,booktabs,tabularx,array}
\usepackage{cite}
\usepackage{xurl}
\usepackage[hidelinks]{hyperref}
\newcommand{\E}{\mathbb{E}}
\newcommand{\ind}{\mathbf{1}}
\newtheorem{proposition}{Proposition}
\newcommand{\extapp}[1]{Appendix~\ref{#1}}
\begin{document}
\title{Calibrating Market-Operator Look-Ahead Prices for Battery Scheduling}
\author{Fanxing~Ning and Jianguo~Zhu%
\thanks{F.~Ning and J.~Zhu are with the School of Electrical and Computer Engineering, The University of Sydney, Sydney, Australia (e-mail: fnin0084@uni.sydney.edu.au; jianguo.zhu@sydney.edu.au). (Corresponding author: Jianguo~Zhu.)}}
\maketitle
\begin{abstract}
Market operators publish look-ahead price projections that battery operators can use at no cost, but the projections are point outputs of deterministic market-clearing runs, and in Australia's National Electricity Market (NEM) large positive projections overstate settled prices, increasingly with lead time. This paper calibrates the five-minute (P5MIN) and pre-dispatch (PD) projections with isotonic distributional regression (IDR), using only data published before each decision, and schedules a battery on the calibrated mean path or on calibrated scenarios with a common rolling controller. On 1004 held-out days in five NEM regions, IDR significantly lowered the continuous ranked probability score in all 13 contrasts with competing baselines, by 9.1\% for P5MIN and 25.0\% for PD against the strongest. For a two-hour battery, the IDR mean path came within 2.55~AUD/MW/day of a non-anticipative multistage benchmark, earned more than two-stage scheduling of the same distribution and halved the lower-tail loss of scheduling on the raw projection. Under the same two-stage scheduler, IDR scenarios earned 59.45~AUD/MW/day more than additive-error scenarios (Holm-adjusted $p=0.0005$).
\end{abstract}
\begin{IEEEkeywords}
Electricity price forecasting, energy storage, forecast calibration, isotonic distributional regression, stochastic scheduling.
\end{IEEEkeywords}
\section{Introduction}\label{sec:intro}
\IEEEPARstart{B}{attery} operators turn uncertain future electricity prices into present charge and discharge decisions. The Australian Energy Market Operator publishes five-minute (P5MIN) and pre-dispatch (PD) price projections for the National Electricity Market (NEM), updated every five and thirty minutes~\cite{aemoP5Data,aemoPDData}. The projections are public and free, so every participant can use them for scheduling. They are point outputs of deterministic market-clearing runs, and their errors cost storage money: Prakash \emph{et al.}~\cite{prakash2025} report increasingly frequent and large PD price errors and the revenue storage loses by following them.

Several studies improve operator projections before scheduling. Khani and Dadash Zadeh~\cite{khani2015} adapt public pre-dispatch prices online, Fabre~\cite{fabre2025} corrects PD projections with a random forest before rolling battery scheduling, and Imannezhad \emph{et al.}~\cite{imannezhad2027} adjust NEM projections by forecast-error quantiles in a conditional price-at-risk (CPR) correction. These corrections keep the projection as a point path or as a pair of buy and sell prices. Probabilistic NEM models can outperform midnight PD projections~\cite{cornell2024}, point models learn from PD and historical inputs~\cite{sinclair2026}, and conformal methods place sequential intervals around P5MIN projections~\cite{wang2026} or calibrate decisions under prediction error~\cite{yeh2025,wu2026}. Isotonic distributional regression (IDR)~\cite{henzi2021} and EasyUQ~\cite{easyuq2024} turn point outputs into predictive distributions, and Lipiecki \emph{et al.}~\cite{lipiecki2024} apply such postprocessing to day-ahead price forecasts. We instead turn the operator projection itself into a full predictive distribution and measure what its mean and scenarios are worth in dispatch.

The value of a better forecast depends on the decision it feeds. Beykirch \emph{et al.}~\cite{beykirch2024} distinguish settings that need expected values, marginal distributions or joint forecasts, Kim \emph{et al.}~\cite{kim2021} and Krishnamurthy \emph{et al.}~\cite{krishnamurthy2018} examine when stochastic scheduling adds storage value, and Maciejowska \emph{et al.}~\cite{maciejowska2026} show that statistical and economic forecast rankings can differ. Decision-focused prediction trains forecasts on the decision error they induce~\cite{elmachtoub2022}, for storage arbitrage on surrogate regret and mean squared error~\cite{sang2022}. Multistage storage policies use stochastic dynamic programming (SDP)~\cite{zheng2022} or learned opportunity values~\cite{baker2024}. A risk-neutral schedule with linear profit depends on the conditional mean price path, and stochastic and risk-aware schedules use predictive distributions; IDR estimates both, conditional on the operator projection. We keep the calibration separate from the scheduler and schedule the dispatched forecasts with one controller, so that profit differences reflect the forecasts and their representation.

This paper builds and evaluates such a calibration layer for the NEM. IDR calibrates the P5MIN and PD projections by region and lead, every input and label is admitted at its publication time in the operator's database, and one rolling controller schedules a battery on the IDR mean path or on IDR scenarios. Unlike~\cite{fabre2025,imannezhad2027}, which correct operator projections before scheduling, the layer turns them into full predictive distributions; unlike~\cite{lipiecki2024,hirsch2026}, which postprocess or evaluate day-ahead price forecasts, it works on the operator's own five-minute and pre-dispatch projections and compares the mean path and the scenarios of the same distribution under one controller. The main contributions are as follows:
\begin{enumerate}
\item Calibration of operator projections. IDR applied to the P5MIN and PD projections lowered the continuous ranked probability score (CRPS) in all 13 contrasts with competing baselines on 1004 held-out days in five NEM regions, including LightGBM and isotonic quantile regression averaging corrections.
\item Decision value under one controller. The IDR mean path came within 2.55~AUD/MW/day of a non-anticipative multistage benchmark and halved the raw projection's lower-tail loss, and under two-stage scheduling IDR scenarios earned 59.45~AUD/MW/day more than additive-error scenarios.
\item A diagnosis of the operator projections. Large positive projections overstate settled prices, increasingly with lead time: after a projection of 10\,000~AUD/MWh the mean settled price was 5630~AUD/MWh at P5MIN 5~min and 1118~AUD/MWh at PD 24~h.
\end{enumerate}
\section{Problem and Information Clock}\label{sec:data}
The decision problem is price-taking energy arbitrage using only information available before each executed action. Let $\mathcal I_t$ denote the information set at decision origin $t$, $f_{t,h}$ an operator projection at lead $h$ and $Y_{t,h}$ its settled target price. Calibration estimates $F_h(y\mid f_{t,h})$; its mean $\mu_{t,h}$ approximates $\E[Y_{t,h}\mid f_{t,h}]$, which need not equal $f_{t,h}$. Table~\ref{tab:design} summarizes the design.
\begin{table*}[t]
\caption{Implemented Policies and Fixed Case Design}\label{tab:design}
\centering\footnotesize
\renewcommand{\arraystretch}{1.05}
\setlength{\tabcolsep}{4pt}
\begin{tabularx}{\textwidth}{@{}p{0.17\textwidth}X@{}}\toprule
Component & Scope \\\midrule
NEM targets & P5MIN RRP, 5--50 min (55 separately); PD six-price half-hour mean, 1--24 h; five regions; 1004 held-out days. \\
Forecast arms & IDR and smoothed IDR; additive and level-binned errors, linear quantiles, Gaussian EMOS, Khani-inspired correction, cross-fitted LightGBM correction (scored, not dispatched), P5MIN-vintage iQRA; raw projection. \\
IDR policies & 2 mean path; 3 99-level mean path; 4--7 two-stage, RN or CVaR, with Schaake or independent ranks. \\
Comparison policies & 1 raw projection; 8 linear-quantile mean path; 9--10 matched-bracket additive errors (two-stage RN, mean path); 11 historical-trajectory errors (two-stage RN); 12 level-binned mean path; 13 Khani-inspired correction; 14--15 CPR-adapted (mean path, two-stage RN); 18 lead-discount raw projection. \\
Benchmarks & 19 non-anticipative RN multistage benchmark over five rank states; 20 perfect foresight (continuous; grid for solver error); 16--17 native threshold plan without and with lagged wrapper (own physical settings). \\
Controller / sensitivities & 40 brackets; CVaR level 0.9, weight 0 (RN) or 0.5; shrinking daily horizon, 50\% endpoints, 30-minute actions, five-minute settlement; two hours primary, one hour NSW1/SA1; quarterly 80/160 brackets, costs 0/10 (base 5) AUD/MWh, four hours. \\
\bottomrule\end{tabularx}
\end{table*}

\subsection{Forecast Products and Targets}
P5MIN updates every five minutes over twelve five-minute periods at nominal leads 0--55~min; PD updates every half-hour over a variable horizon of 16 to 39.5 hours~\cite{aemoP5Data,aemoPDData,aemoConstraintFAQ}. We use pricing solutions (\texttt{INTERVENTION=0})~\cite{aemoPDData} and final regional reference prices (RRP)~\cite{aemoDispatchData}. The P5MIN target is the five-minute RRP; the PD target is the mean of the six final five-minute RRPs in its half-hour. Nominal lead is target end minus scheduled run label, and the lead-0 P5MIN period is not a future target. NEM market time is fixed AEST (UTC+10)~\cite{aemoGlossary}, and midnight-ending intervals belong to the preceding delivery date.

\subsection{Availability and Label Admission}
\begin{figure}[t]
\centering
\includegraphics[width=\columnwidth]{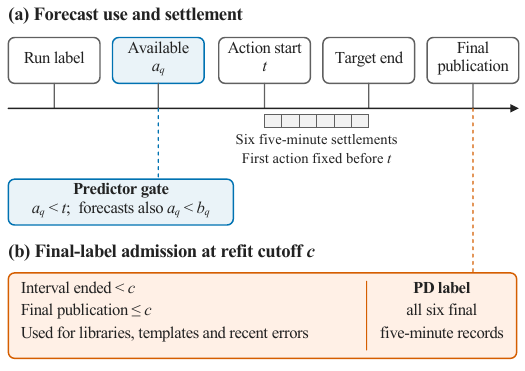}
\caption{Information clock (schematic). Run labels set nominal lead; availability is the database publication time. Predictor gates are strict; final-label admission at a refit cutoff permits equality.}\label{fig:clock}
\end{figure}

Every predictor record $q$, including a realized-price feature or an earlier forecast vintage, must have availability $a_q<t$; a forecast must also precede its own target start $b_q$, so $a_q<b_q$. Run labels set nominal lead only; availability $a_q$ is the latest pricing-row \texttt{LASTCHANGED} time of the run, which we use as a proxy for forecast availability. Final outcomes enter a fitting library, trajectory template or recent-error history only when their intervals ended before cutoff $c$ and their final \texttt{LASTCHANGED}$\le c$; a PD label requires all six final records. For a P5MIN query, the PD match is the latest run available before both the enclosing half-hour start and the query; fixed fallbacks for missing inputs are listed in \extapp{app:clock}. Figure~\ref{fig:clock} distinguishes these clocks.

\begin{figure*}[t]
\centering
\includegraphics[width=\textwidth]{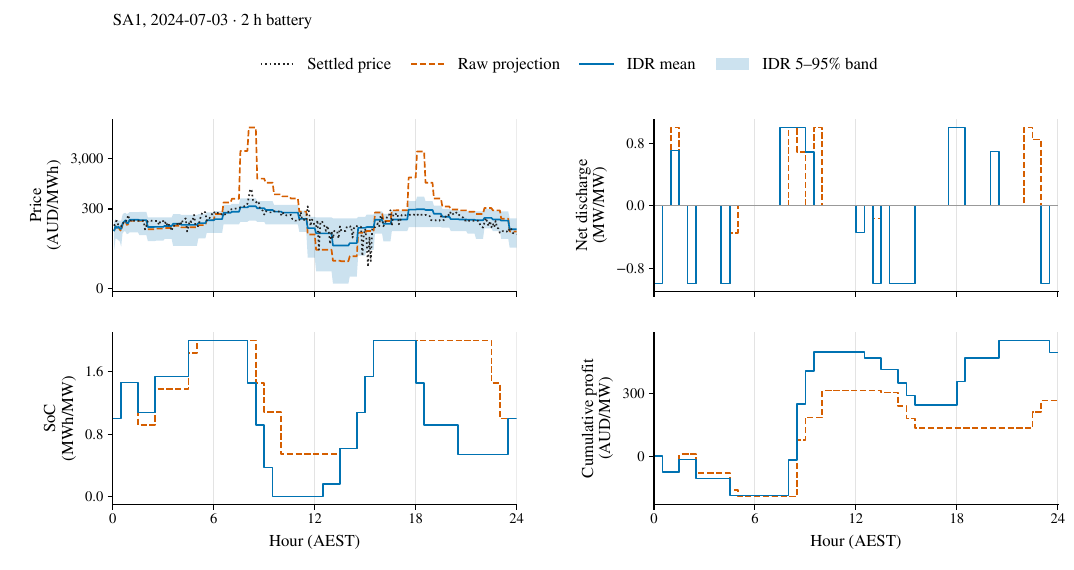}
\caption{Running example, SA1, July 3, 2024, two-hour battery. Top left: midnight raw projection, IDR mean with 5--95\% predictive band, and settled five-minute price (symmetric-logarithmic axis). Other panels: executed net discharge, state of charge and cumulative realized profit per MW under raw-projection and IDR mean-path scheduling; actions follow half-hourly replans; the price panel shows the midnight forecast.}\label{fig:example}
\end{figure*}

\textit{Running example:} On July 3, 2024 in SA1 (Fig.~\ref{fig:example}), the midnight raw projection anticipated spikes far above the settled prices, whereas the IDR mean stayed close to them. The raw-projection schedule kept the battery full until 22:00; the IDR mean path discharged from 17:30 and earned 495.59~AUD/MW over the day, against 265.68. The day is the lower-median day by daily price range (707.39~AUD/MWh) among the SA1 days of the quarterly subsample (Section~\ref{sec:sens}) with a settled five-minute price above 300~AUD/MWh.
\section{Calibration and Scenario Construction}\label{sec:method}
This section turns each operator projection into a predictive distribution of the settled price and then into the two representations that the controller uses, a mean path and 40 scenarios. Models are fitted separately by region, product and lead bucket on the preceding 90 days of admitted outcomes; P5MIN uses exact leads, and PD buckets end at 60, 120, 240, 480, 960 and 1440 minutes. IDR and the other conditional models refit weekly, at 00:00 AEST on Mondays. The additive-error baseline refits daily when scored as a forecast and weekly when it feeds the matched-bracket scheduler (settings in \extapp{app:arms}).

\subsection{Conditional Distributions and Baselines}
IDR~\cite{henzi2021} is the calibration studied here. It fits $\ind(Y_i\le y)$ by isotonic least squares, with CDF values nonincreasing in the projection, so it assumes only that a higher projection shifts the distribution of the settled price upward and has no tuning parameters. The fit retains all distinct outcomes, interpolates between projection levels, clamps exterior queries and gives tied projections equal probabilities. Because discrete isotonic fits produce out-of-sample probability integral transform spikes~\cite{biegert2026}, smoothed IDR interpolates the CDF linearly between outcomes.

The additive empirical-error baseline translates the error CDF, $F^{\mathrm{add}}(y\mid f)=G_{c,h}(y-f)$, and level-binned residual calibration conditions errors on projection deciles. Linear quantile regression fits $a_\tau+b_\tau f$ at $\tau=.01,\ldots,.99$ on the raw scale and rearranges quantiles. A Gaussian ensemble model output statistics (EMOS) adaptation~\cite{gneiting2005} fits a location and a positive scale, both linear in $\operatorname{asinh}(f)$, to $\operatorname{asinh}(Y)$ by minimum CRPS. The Khani-inspired correction adds the mean published error of the preceding 24 hours at the exact lead, with residual quantiles, following the online use of historical prices in~\cite{khani2015}. The LightGBM point correction minimizes squared error on projection, path, lead, calendar and admissible recent-price and error features, with feature-independent residual quantiles cross-fitted by week. Isotonic quantile regression averaging (iQRA)~\cite{iqra2025} combines the current and preceding P5MIN projections and the matched PD projection with nonnegative coefficients and a free intercept at 99 levels.

\subsection{Matched Decision Representations}
For $S=40$ equal-weight members, the marginal bracket means $m_s=S\int_{(s-1)/S}^{s/S}F^{-1}(v)\,dv$ preserve the mean, $S^{-1}\sum_{s}m_s=\E_F[Y]$. The matched additive-error representation uses the same brackets and templates as IDR and integrates the piecewise-linear empirical quantile function of all errors. A historical-trajectory practice pipeline adds sampled complete error paths to the projection, akin to the scenarios of~\cite{yurdakul2023}. IDR and linear quantile regression also have mean-path controls that use the same piecewise-linear inverse at 99 levels with constant endpoint extensions, and every mean-path policy uses the column means of the controller's scenario array, so the IDR mean path uses the exact mean of the fitted distribution and the 99-level mean path the mean of the interpolated 99-level quantile function.

The latest eligible P5MIN run covers near targets and PD the remaining half-hours to midnight. Schaake rearrangement~\cite{clark2004,grothe2023} orders members by 40 complete error trajectories, drawn with a fixed seed from the preceding 90 days at the same time of day and P5MIN/PD mix; P5MIN members are reordered before half-hour averaging, and each PD value repeats across six slots. The independent variant permutes half-hour members, preserving marginals and means.

\subsection{Adapted Practical Price Corrections}\label{sec:cpr}
The CPR-adapted baseline implements the correction of~\cite{imannezhad2027}. For errors $e=f-Y$ in the preceding 28 days at the same half-hour slot, with tail means $\underline e$ below the 5th and $\overline e$ above the 95th percentile, population standard deviation $\sigma$ and $\gamma=0.2\operatorname{expit}((\sigma-100)/100)$, the buy and sell vectors are $f^{\mathrm b}=f-\gamma\min(\underline e,0)$ and $f^{\mathrm s}=f-\gamma\max(\overline e,0)$, with the original volatility safeguard. The adaptation uses the common clock, battery, endpoints, cost and controller, and its two-stage variant adds centered empirical residuals, as 40 bracket means arranged by the IDR templates, to each vector; planning profit in~\eqref{eq:profit} uses $f^{\mathrm s}_{s,j}d_{s,j}-f^{\mathrm b}_{s,j}c_{s,j}$ (adaptations in \extapp{app:practice}). A lead-discount comparator adapts uncertainty discounting~\cite{bhattacharjee2025}, $\widetilde f_\ell=\bar f+0.90^\ell(f_\ell-\bar f)$ with $\bar f$ the current half-hour path mean and lead index $\ell$, its parameter tuned on development data.

\subsection{Information Tests}\label{sec:information}
Cross-product-conditioned P5MIN IDR fits IDR within warm-up terciles of the difference between the P5MIN and matched PD projections and falls back to scalar IDR when the match is missing or a tercile has fewer than 100 library rows. Two gradient-boosting spike learners use the region's own projection, lead and calendar; only one of them also receives the published history of realized prices. Both use the same development-selected settings, refit monthly and train on a 90-day library. Chitsaz \emph{et al.}~\cite{chitsaz2018} feed high-frequency realized prices into rolling storage forecasts; here the with/without-history contrast isolates that information.
\section{Rolling Controllers}\label{sec:controller}
\subsection{Battery, Objective and Execution}
All policies except the benchmarks share one rolling controller, the common controller described here. A price-taking battery has power $P=100$~MW, capacity $E=DP$ with duration $D=2$~h, one-way efficiency $\eta=\sqrt{0.85}$ and grid-side charge/discharge cost $k=5$~AUD/MWh; results are reported per MW. Power is constant over $\Delta=0.5$~h and settled on six five-minute prices. Each day starts at $E/2$, and the horizon shrinks to midnight with terminal energy $E/2$. At decision $t$, scenario $s$ with prices $p_{s,j}$ and half-hour $j$, charge $c$, discharge $d$, direction $z$ and energy $e$ satisfy
\begin{align}
 e_{s,j+1}&=e_{s,j}+\Delta(\eta c_{s,j}-d_{s,j}/\eta),\label{eq:soc}\\
 0\le c_{s,j}&\le P(1-z_{s,j}),\quad 0\le d_{s,j}\le Pz_{s,j},\nonumber\\
 0\le e_{s,j}&\le E,\quad z_{s,j}\in\{0,1\},\nonumber\\
 e_{s,0}&=e_t,\quad e_{s,H_t}=E/2.\nonumber
\end{align}
The first action is common across scenarios. Scenario net profit is
\begin{equation}
 \Pi_s=\Delta\sum_j[p_{s,j}(d_{s,j}-c_{s,j})-k(c_{s,j}+d_{s,j})].\label{eq:profit}
\end{equation}
With the conditional value-at-risk (CVaR) formulation of~\cite{rockafellar2000} for losses, the controller solves
\begin{align}
 \max\quad&S^{-1}\sum_s\Pi_s-\lambda\left(\zeta+
 \frac{\sum_s v_s}{(1-\alpha)S}\right),\label{eq:objective}\\
 &v_s\ge-\Pi_s-\zeta,\quad v_s\ge0,\quad\alpha=0.9,\nonumber
\end{align}
with $\lambda=0$ (risk-neutral, RN) or $0.5$ (risk-averse, CVaR). Only the common first action executes, after which stored energy and forecasts update. Two-stage planning assumes that the remaining scenario path becomes known after that action, an optimistic continuation that rolling execution retains. Dynamic programming moves between nodes of a 4000-interval state-of-charge grid. Perfect foresight uses continuous mixed-integer optimization with the same physics and endpoints; a grid version measures solver error.

\subsection{Mean Sufficiency as Certainty Equivalence}\label{sec:mean}
For a complete schedule fixed before prices, with affine profit and price-independent constraints, linearity gives $\max_a\E[\Pi(a,\mathbf p)]=\max_a\Pi(a,\E[\mathbf p])$, the certainty-equivalence property of linear objectives. Proposition~1 states its extension to stagewise actions, following~\cite{beykirch2024,kim2021,hirsch2026}; its key condition is that each stage's conditional mean price, given the information available when that stage's action is chosen, is fixed in advance.
\begin{proposition}[Certainty equivalence for pre-price actions]
Fix a conditional price model at one replan, and let $\mathcal F_j$ be the information available when action $a_j$ is chosen, before price $p_j$ is revealed. Suppose $\E[p_j\mid\mathcal F_j]=\mu_j$ for deterministic $\mu_j$ and every $j$, so that no information arriving before stage $j$ changes its conditional mean. Assume integrable prices, affine profit, deterministic price-independent feasibility and identical terminal treatment. Then the risk-neutral multistage optimal value equals the deterministic mean-path value, and a mean-path optimizer is an optimal multistage policy.
\end{proposition}
For any admissible policy, iterated expectation gives $\E[p_j(d_j-c_j)]=\mu_j\E[d_j-c_j]$, so its expected profit is the expected mean-path profit of its realized actions, which are feasible for the deterministic problem; no convexity is needed. Hence no non-anticipative policy, including rolling execution of the first action of a two-stage plan, has higher expected profit than the mean path under these assumptions.
The rolling mean-path policy is the counterpart of the rolling intrinsic policy of merchant commodity storage, a heuristic that sequentially reoptimizes a simple model and is nearly optimal in many realistic settings~\cite{lai2010,secomandi2015}.

\subsection{Non-Anticipative Multistage Benchmark}\label{sec:multistage}
The risk-neutral SDP benchmark ranks the same 40 past-only calibrated arrays, aggregated to half-hours, into five groups of eight per half-hour, represented by group-mean prices that preserve stage means; smoothed adjacent-state counts give doubly stochastic transitions that preserve uniform stage marginals (details in \extapp{app:scen}). With state prices $p_{j,q}$, transitions $T_{j-1}(i,q)$ and feasible destination energies $A(e)$, for $j\ge1$
\begin{equation}
\begin{split}
 V_j(e,i)=\max_{e'\in A(e)}\sum_{q=1}^{5}&T_{j-1}(i,q)\\
 &\times[r(p_{j,q},e,e')+V_{j+1}(e',q)],
\end{split}\label{eq:nonanticipativity}
\end{equation}
with uniform root probabilities, terminal value zero at $E/2$ and $-\infty$ otherwise, and the physics, grid and tie rule of the common controller; expectation sits inside the maximum because an action precedes its own price. Each replan resets the root from the admissible forecasts.

Its transitions make the next stage's conditional mean, $\sum_q T_{j-1}(i,q)p_{j,q}$, depend on the current state $i$, which Proposition~1 excludes, so the benchmark can gain from recourse.

\textit{Native practice policies:}\label{sec:native} The native threshold rule of~\cite{imannezhad2027}, a dual-price optimization, is adapted to plan once a day from a strict midnight PD plan with its original efficiency, energy bounds and cost, without and with its lagged real-price wrapper (\extapp{app:practice}).
\section{Case Design and Evaluation}\label{sec:design}
\subsection{Chronology and Coverage}
The warm-up is October 2021--September 2022. Main development uses NSW1 and SA1 in October 2022--December 2023, and spike-learner development includes all five regions. The held-out period is January 2024--September 2026 in NSW1, QLD1, SA1, TAS1 and VIC1, and all forecast arms and storage policies were run on all 1004 held-out days in every region. Missing vintages remain missing, June 12--24, 2022 is excluded from training libraries, and evaluation retains all market episodes.

\subsection{Endpoints and Conditional-Bias Diagnostic}
Forecasts are scored by raw-price CRPS~\cite{gneiting2007}, approximated at 99 levels by $2\sum_{q=1}^{99}\rho_{q/100}(Y-Q_{q/100})/99$ with $\rho_\tau(v)=v(\tau-\ind(v<0))$; for a point projection this equals the absolute error. CORP mean reliability~\cite{gneiting2023} diagnoses the raw projection's conditional mean: it fits an increasing isotonic regression of realized prices on the projection, evaluated on a fixed grid with 90\% pointwise bands from the first 1000 joint block-bootstrap draws and pair counts per bin.
\begin{figure*}[t]
\centering
\includegraphics[width=\textwidth]{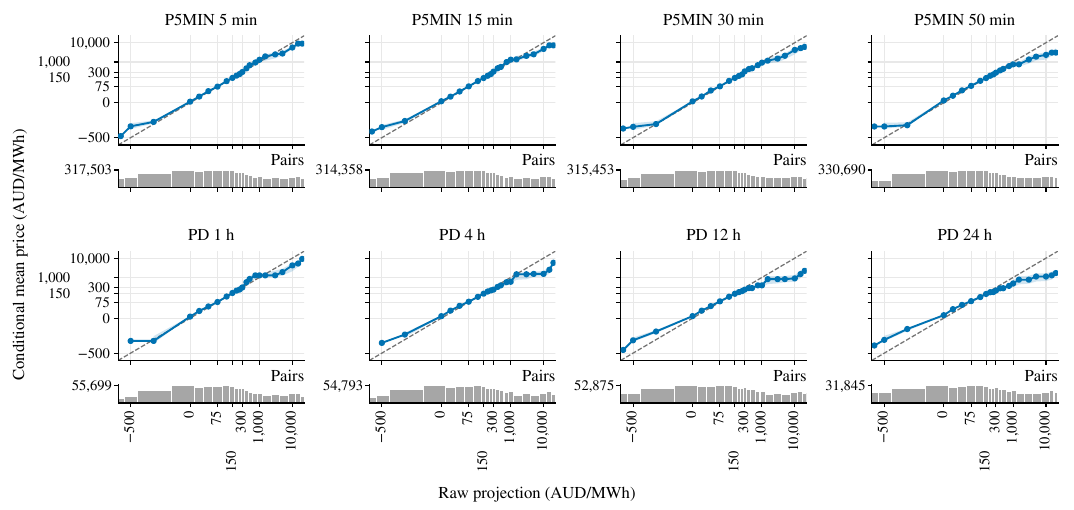}
\caption{Large positive raw projections overstate the settled price, increasingly with lead time. Conditional mean of the settled price given the raw projection (CORP reliability) at four P5MIN and four PD leads, five regions, 1004 held-out days. Dots: grid estimates; shaded: 90\% pointwise block-bootstrap bands; dashed: identity; bars: pairs per grid bin, largest count marked. Symmetric-logarithmic axes; prices are linear within $\pm100$ AUD/MWh.}\label{fig:bias}
\end{figure*}

Operating endpoints are realized net profit in AUD/MW/day; lower CVaR(5\%), the mean of the worst 5\% of realized daily profits with fractional boundary weighting, computed per region and then averaged over regions with equal weights; and perfect-foresight capture, total profit over regions and common days divided by the perfect-foresight total (undefined for native practice policies).

\textit{Sensitivities and planning diagnostics:}\label{sec:sens} A fixed quarterly subsample, days 1--7 of January, April, July and October in each region and year, carries sensitivities to 80 and 160 brackets, to costs $k=0$ (as in~\cite{imannezhad2027}) and $k=10$~AUD/MWh, and to a four-hour battery. For each two-stage policy, the optimism gap is the planned objective at midnight minus the profit realized over the day.

\subsection{Statistical Inference}\label{sec:inference}
For baseline $b$, the forecast estimand is $5^{-1}\sum_r(1-\mathcal L_{\mathrm{IDR},r}/\mathcal L_{b,r})$, where $\mathcal L$ is the regional mean raw-price CRPS on common pairs. The forecast family has 13 calibration contrasts, IDR against each baseline of Table~\ref{tab:forecast-results} for P5MIN 5--50~min and PD 1--24~h, and two spike contrasts of the history learner against IDR exceedance probabilities and against the no-history learner (Brier score for RRP $>300$~AUD/MWh, leads 15, 30 and 45~min pooled). These 15 tests are two-sided with Holm adjustment at $\alpha=0.05$~\cite{holm1979}.

The decision family uses the two-hour battery and the five-region equal-weight mean profit difference. Its five two-sided Holm-adjusted tests at $\alpha=0.05$ (Table~\ref{tab:decision-results}) compare IDR with additive errors under matched-bracket Schaake two-stage RN scheduling, which fixes representation, templates and controller and lets fitted means differ; the IDR mean with the raw projection (location); IDR with linear quantiles under shared 99-level means; the IDR mean with the CPR-adapted mean, which keeps dual prices; and the multistage benchmark with the IDR mean. Other contrasts are reported with 95\% intervals.

Paired inference uses 10\,000 noncircular seven-day moving-block draws on common dates, resampling regions jointly without bridging gaps~\cite{kuensch1989}; ratios and CVaR are recomputed within each draw. Unadjusted pointwise 95\% percentile intervals accompany centered two-sided bootstrap tests, and 14- and 28-day blocks assess sensitivity. A Monte Carlo $p$ equals $(k+1)/10\,001$, where $k$ counts centered draws at least as extreme as the estimate, so Holm-adjusted values of 0.0015 (forecast family) and 0.0005 (decision family) correspond to $k=0$. All design choices, including the rolling refit rules, were fixed on development data, and the held-out period was evaluated once.
\section{Forecast and Information Results}\label{sec:forecast-results}
\subsection{Scores and Conditional Bias}
IDR lowered the 99-level raw-price CRPS in all 13 calibration contrasts (Table~\ref{tab:forecast-results}), by 9.1\% for P5MIN against vintage iQRA and 25.0\% for PD against the LightGBM correction, the strongest baselines, and by 15.5--44.8\% and 28.5--77.0\% against the others. All 13 contrasts remain significant after Holm adjustment, also with 14- and 28-day blocks; the largest adjusted $p$ was 0.0122 (vintage iQRA).

The raw projection is conditionally biased at high prices, increasingly with lead time (Fig.~\ref{fig:bias}). The figure shows the conditional mean of the settled price given the raw projection, the quantity that the IDR mean approximates. Near typical prices (75--150 AUD/MWh) it stays within 8\% of the projection at every displayed lead. After a projection of 10\,000 AUD/MWh the mean realized price was 5630 AUD/MWh at P5MIN 5 min and 2332 at 50 min, with 90\% bands [4632, 6548] and [1336, 3223], and fell from 4219 [2090, 5479] at PD 1 h to 1118 [656, 1635] at 24 h.
\begin{table}[t]
\caption{Relative CRPS Gains of IDR and Information Tests}\label{tab:forecast-results}
\centering\footnotesize\setlength{\tabcolsep}{4pt}
\begin{tabular}{@{}lcc@{}}\toprule
Gain (\%) against & P5MIN 5--50 min & PD 1--24 h \\\midrule
Additive errors & 29.0 [22.6, 34.9] & 65.2 [58.8, 70.3] \\
Level-binned errors & 26.5 [20.0, 32.6] & 60.3 [53.0, 66.1] \\
Linear quantiles & 15.5 [8.9, 21.4] & 28.5 [23.1, 34.1] \\
Gaussian EMOS & 21.2 [14.9, 26.8] & 38.0 [31.0, 43.8] \\
Khani-inspired & 44.8 [39.0, 50.2] & 77.0 [72.1, 80.7] \\
LightGBM correction & 27.4 [22.4, 32.2] & 25.0 [19.4, 30.3] \\
Vintage iQRA & 9.1 [2.3, 15.2] & -- \\\midrule
\multicolumn{3}{@{}l}{Absolute CRPS (AUD/MWh)}\\
IDR; smoothed IDR & 25.73; 25.72 & 31.98; 31.92 \\
Raw projection & 41.71 & 107.79 \\\midrule
\multicolumn{3}{@{}l}{Spike Brier difference $\times10^{3}$ (RRP $>300$; 15, 30, 45 min)}\\
History learner vs IDR & \multicolumn{2}{c}{0.0 [$-0.4$, 0.5]; Holm $p=0.97$}\\
With vs without history & \multicolumn{2}{c}{$-1.3$ [$-1.9$, $-0.8$]; Holm $p=0.0021$}\\\midrule
\multicolumn{3}{@{}l}{Cross-product gain, P5MIN (\%, 90\% interval)}\\
5--50 min & \multicolumn{2}{c}{0.16 [$-0.88$, 1.28]}\\
55 min & \multicolumn{2}{c}{4.0 [2.4, 5.6]}\\
\bottomrule
\end{tabular}
\par\vspace{2pt}{\footnotesize Gains $100(1-\mathcal L_{\mathrm{IDR}}/\mathcal L_b)$, five regions weighted equally, 1004 days. Holm-adjusted $p=0.0015$ (no centered draw of 10\,000 as extreme) except vintage iQRA (0.0122). Brackets: 95\% intervals unless stated.}
\end{table}

\subsection{Information Tests and Transfer to New Zealand}\label{sec:compact-results}
Two tests ask whether information beyond the P5MIN projection sharpens IDR. For RRP $>300$~AUD/MWh, the IDR exceedance probabilities and a learner that also uses published realized-price history both had a Brier score of 0.0081 (Holm $p=0.97$), although that history lowered the learner's own Brier score from 0.0093 to 0.0081 (Holm $p=0.0021$). Conditioning P5MIN IDR on the P5MIN--PD projection difference lowered CRPS by 0.16\% at 5--50~min (90\% interval $[-0.88, 1.28]$) and by 4.0\% at lead 55~min, which has no earlier P5MIN vintage.

The transferable arms were also applied to New Zealand's short and long price-responsive schedules (PRSS, PRSL)~\cite{eaForecast,emiFinal} in 2023--2024 (\extapp{app:nz}). There, the CRPS of IDR was 0.49--12.55\% (PRSS) and 0.95--15.02\% (PRSL) higher than that of the other transferable arms; in 2023 IDR scored best for PRSL (24.97~NZD/MWh, against 25.29--26.63 for the non-IDR arms), and July--September 2024 accounted for 86.6\% (PRSS) and 98.9\% (PRSL) of its 2024 excess CRPS over linear quantiles.
\section{Storage Decision Value}\label{sec:storage-results}
\begin{figure*}[t]
\centering
\includegraphics[width=\textwidth]{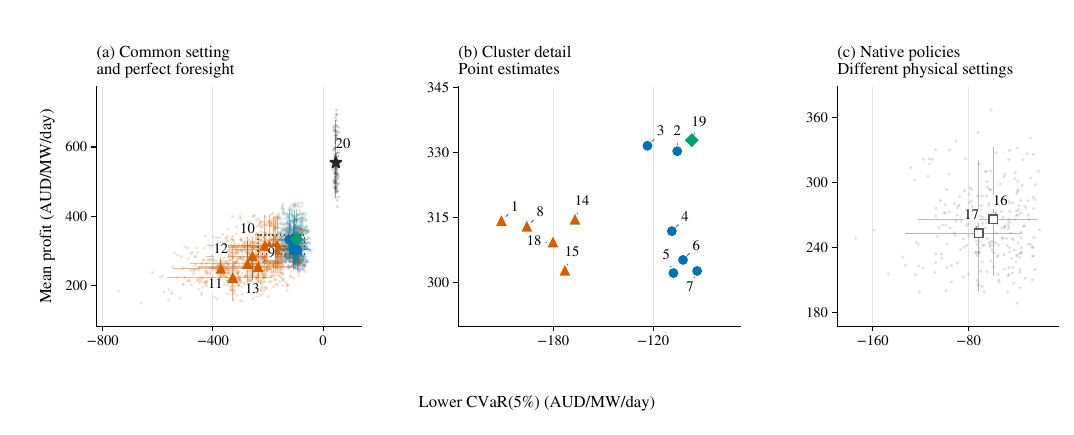}
\caption{Mean realized profit against lower CVaR(5\%) of daily profit, two-hour battery, five regions, 1004 days; numbers are the policies of Table~\ref{tab:design}. (a) Common physical setting and perfect foresight, with marginal 95\% intervals and joint block-bootstrap draws; the dotted box marks the region enlarged in (b), which shows point estimates. (c) Native practice policies, which use different physical settings. Circles: IDR policies; triangles: other common-controller policies; diamond: multistage benchmark; star: perfect foresight; squares: native policies.}\label{fig:frontier}
\end{figure*}
\begin{figure}[t]
\centering
\includegraphics[width=\columnwidth]{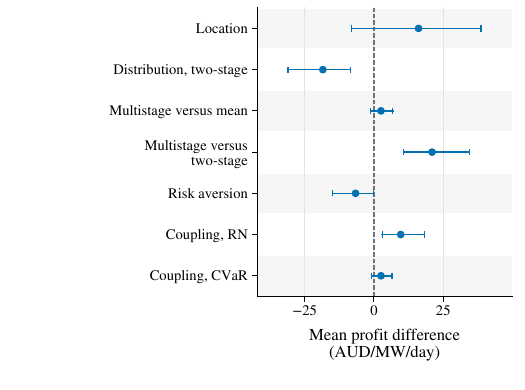}
\caption{Paired mean-profit differences with 95\% intervals, two-hour battery, five regions, 1004 days. Location: IDR mean minus raw projection; distribution: IDR two-stage RN minus IDR mean; multistage versus mean and versus two-stage: benchmark minus each IDR policy; risk aversion: CVaR minus RN; coupling: Schaake minus independent ranks (RN and CVaR). The location and multistage-versus-mean lanes are primary tests (Table~\ref{tab:decision-results}).}\label{fig:bridge}
\end{figure}

\subsection{Main Decision Contrasts}
With brackets, templates and controller held fixed, IDR scenarios earned 59.45~AUD/MW/day more than additive-error scenarios (95\% interval [32.62, 83.28]; Holm-adjusted $p=0.0005$, also with 14-day blocks, and 0.0025 with 28-day blocks; Table~\ref{tab:decision-results}; by region and year in \extapp{app:add}), raising two-stage profit from 252.40 to 311.85~AUD/MW/day.
\begin{table}[t]
\caption{Primary Decision Contrasts, Two-Hour Battery}\label{tab:decision-results}
\centering\footnotesize\setlength{\tabcolsep}{3pt}
\begin{tabular}{@{}lccc@{}}\toprule
Contrast & Mean profit & Holm $p$ & Lower CVaR(5\%) \\\midrule
IDR vs additive-error & 59.45 & 0.0005$^\ast$ & 126.90 \\
\quad two-stage scenarios & [32.62, 83.28] & & [23.09, 296.44] \\\addlinespace[2pt]
IDR mean vs & 16.08 & 0.497 & 105.63 \\
\quad raw projection & [$-7.95$, 38.61] & & [8.78, 277.91] \\\addlinespace[2pt]
IDR vs linear-quantile & 18.63 & 0.063 & 72.49 \\
\quad 99-level means & [3.36, 32.95] & & [$-14.73$, 227.38] \\\addlinespace[2pt]
IDR mean vs & 15.75 & 0.497 & 61.42 \\
\quad CPR-adapted mean & [$-8.27$, 39.35] & & [$-21.71$, 203.86] \\\addlinespace[2pt]
Multistage vs & 2.55 & 0.497 & 8.79 \\
\quad IDR mean & [$-1.14$, 6.84] & & [$-2.04$, 24.66] \\
\bottomrule\end{tabular}
\par\vspace{2pt}{\footnotesize Candidate minus baseline in AUD/MW/day, five regions weighted equally, 1004 days; brackets: 95\% intervals; $^\ast$no centered draw of 10\,000 as extreme. Positive lower-CVaR differences mean a less severe lower tail.}
\end{table}

The multistage benchmark earned 2.55~AUD/MW/day more than the IDR mean path (95\% interval [$-1.14$, 6.84]); the upper end of the interval is 2.1\% of mean-path profit. The IDR mean path earned 16.08 more than the raw projection and 15.75 more than the CPR-adapted mean, and IDR earned 18.63 more than linear quantiles under shared 99-level means; these three differences were not significant after Holm adjustment ($p$ 0.063--0.497).

By region, the gain of IDR scenarios over additive-error scenarios was largest in QLD1 and NSW1 (125.32 and 110.94). On the quarterly subsample, it was 55.37--65.26 across costs of 0, 5 and 10~AUD/MWh and 56.10 for a four-hour battery (\extapp{app:sens}).

\subsection{Profit, Downside and Capture}
Among the policies (Fig.~\ref{fig:frontier}), the multistage benchmark, IDR 99-level mean path and IDR mean path earned the most (332.81, 331.51 and 330.26~AUD/MW/day), capturing 60.0\%, 59.7\% and 59.5\% of perfect-foresight profit (554.85), against 56.6\% for the raw projection. The IDR mean paths were the most profitable deterministic policies: the CPR-adapted mean earned 314.51, and the additive-error, level-binned and Khani-inspired corrections earned less than the raw projection (261.36, 247.14 and 283.33 against 314.17). The IDR mean path halved the raw projection's lower-tail loss: its lower CVaR(5\%) was $-105.54$ against $-211.17$ (difference 105.63 [8.78, 277.91]).

\subsection{Where the Decision Gains Arise}\label{sec:mechanism}
Large positive raw projections exceed the conditional mean of settled prices (Fig.~\ref{fig:bias}), and the IDR mean path gained on ordinary days in every year. On the 3680 region-days without a spike, it earned more than the raw projection in each year (14.23, 5.21 and 4.35~AUD/MW/day in 2024, 2025 and 2026). On the 1340 spike region-days, with a settled five-minute price above 300~AUD/MWh in that region, it earned on average 39.37~AUD/MW/day more (124.87 in 2024, $-41.55$ in 2025 and $-155.50$ in 2026; \extapp{app:add}).

\subsection{Mean Path Versus Two-Stage Planning}\label{sec:bridge}
With IDR inputs, the mean path earned more than two-stage scheduling of the same distribution (Fig.~\ref{fig:bridge}): two-stage RN scheduling earned 18.41~AUD/MW/day [8.48, 30.93] less than the IDR mean path while trading less (daily throughput 6.81 against 7.33~MWh/MW), and the multistage benchmark, using the same templates without revealing future prices, earned 20.96 [10.71, 34.50] more than the two-stage schedule. Within two-stage scheduling of IDR scenarios, the CVaR objective lowered mean profit by 6.62~AUD/MW/day [$-14.81$, $-0.25$] relative to RN, and Schaake coupling raised RN profit by 9.65 [2.97, 18.12] relative to independent ranks. The midnight two-stage plan overstated the profit realized over the day by 303.41~AUD/MW/day [240.93, 365.28] under IDR, against 3462.38 under matched-bracket additive errors. On the quarterly subsample, 80 or 160 brackets changed two-stage profit by at most 0.08 (\extapp{app:sens}).
\section{Discussion}\label{sec:discussion}
The decision results are consistent with Proposition~1, under whose conditions a risk-neutral battery with linear profit needs only the conditional mean price path: the IDR mean path came close to a benchmark that can gain from recourse while solving in a median of at most 0.20~s per region-day, against 4.19~s for two-stage scheduling (quarterly subsample, \extapp{app:scen}). Two-stage planning treats the remaining price path as known after the first action, which is consistent with its lower profit and its overstated midnight plans in Section~\ref{sec:bridge}. Where a two-stage scheduler is already in place, IDR scenarios are a better input than additive-error scenarios. Because the calibration layer is separate from the scheduler, its forecasts can also feed five-minute bidding and co-optimization with frequency control ancillary services.
\section{Conclusion}\label{sec:conclusion}
This paper turned the market operator's free P5MIN and PD price projections into calibrated predictive distributions with IDR, using only data published before each decision. On 1004 held-out days in five NEM regions, the calibrated forecasts improved on every competing baseline in CRPS, and a rolling battery controller scheduled on their mean path came close to a multistage benchmark while halving the lower-tail loss of scheduling on the raw projection. The calibration uses only the operator's public projections and settled prices, so any NEM participant can apply it.
\appendices
\renewcommand{\theHsection}{app.\Alph{section}}
\section{Overview}\label{app:overview}
Policy numbers follow Table~\ref{tab:design}. All decision results refer to the two-hour battery and the five NEM regions weighted equally unless stated. Brackets give 95\% pointwise percentile intervals from 10\,000 noncircular seven-day moving-block draws.

\section{Information Clock and Admission}\label{app:clock}
\subsection{Lead Structure and Scored Pairs}
A P5MIN run covers twelve five-minute periods at nominal leads 0--55~min. The lead-0 period is not a future target, so the scored leads are 5--55~min; the primary range is 5--50~min, the leads for which an earlier P5MIN vintage exists, and lead 55~min, which has none, is reported separately. Table~\ref{tab:pairs} gives the scored IDR pairs per lead. PD coverage declines beyond 16~h because the PD horizon varies with the run time.

\begin{table}[!tbp]
\caption{Scored Pairs per Lead, Five Regions, 1004 Held-Out Days}\label{tab:pairs}
\centering\footnotesize
\begin{tabular}{@{}lrr@{}}\toprule
Product and lead & Scored pairs & Share of nominal (\%) \\\midrule
P5MIN, each lead 5--55 min & 1\,445\,675 & 99.994 \\
PD, each lead 1--16 h & 240\,945 & 99.994 \\
PD 16.5 h & 235\,925 & 97.910 \\
PD 20 h & 200\,785 & 83.327 \\
PD 24 h & 160\,625 & 66.660 \\\midrule
P5MIN 5--50 min, total & 14\,456\,750 & \\
PD 1--24 h, total & 10\,641\,695 & \\
\bottomrule\end{tabular}
\par\vspace{2pt}{\footnotesize Nominal targets: 288 (P5MIN) or 48 (PD) per lead, region and day.}
\end{table}

\subsection{Clock Audit}
In all 240\,960 held-out replans (5020 region-days of 48 half-hours), every forecast entering a replan was published, by its \texttt{LASTCHANGED} time, at least 130~s before the action started and before its own target start. Each replan drew its 40 Schaake templates from 89 eligible complete trajectories.

\subsection{Label Admission and Exclusions}
Beyond the admission rule of Section~\ref{sec:data}, June 12--24, 2022 is excluded from training libraries, whereas evaluation retains all market episodes. The October 2022 all-runs directory has no PD price file~\cite{aemoOctoberArchive}, so source-flagged incomplete October and early-November 2022 targets are excluded from development PD comparisons; the held-out period is unaffected.

\subsection{Missing-Input Fallbacks}
Every query is scored; missing auxiliary inputs take the following fallbacks. Cross-product IDR falls back to scalar IDR when the P5MIN--PD projection difference is missing or its tercile holds fewer than 100 library rows. iQRA replaces a missing earlier P5MIN vintage or PD match by the current own projection. LightGBM replaces a missing feature by its library median and adds a missing-value indicator for every feature. The Khani-inspired correction is zero when no admissible error exists in the preceding 24~h. Level-binned calibration uses the pooled error quantiles for an empty decile. The CPR-adapted policies need one admissible observation per half-hour slot, which every held-out day had.

\section{Forecast Arms}\label{app:arms}
\textit{Evaluated arms:} The 13 calibration contrasts compare IDR with the baselines of Table~\ref{tab:forecast-results}; vintage iQRA and cross-product IDR apply to P5MIN only. Spike prediction for RRP $>300$~AUD/MWh compares the IDR exceedance probability with the learners with and without published price history. The policies of Table~\ref{tab:design} were dispatched.

\textit{IDR and smoothed IDR:} IDR~\cite{henzi2021} is fitted on the 90-day label-gated library of each region, product and lead bucket. Tied projections share equal probabilities, queries between projection levels are interpolated, and queries outside the library range take the nearest fitted CDF. Smoothed IDR interpolates each fitted CDF linearly between consecutive outcomes. Quantiles at the 99 levels $\tau=0.01,\ldots,0.99$ are the inverse CDF.

\textit{Additive and level-binned errors:} The additive baseline adds the empirical errors (outcome minus projection) of the library to the projection. Level-binned calibration splits the library by projection deciles and uses the error quantiles within the query's decile.

\textit{Linear quantile regression:} The 99 quantile regressions on the standardized projection are solved as dual linear programs with HiGHS and accepted only after a primal--dual gap and feasibility check; a failed solve is repeated from a cold start or by an interior-point method. Predicted quantiles are rearranged by sorting.

\textit{Gaussian EMOS:} With $z=\operatorname{asinh}(f)$ standardized by its library mean and standard deviation to $\tilde z$, the predictive distribution of $\operatorname{asinh}(Y)$ is Gaussian with
\begin{equation}
\mu=\theta_0+\theta_1\tilde z,\qquad \sigma=\theta_2+\theta_3\tilde z,
\end{equation}
where $\sigma$ is constrained positive at the extremes of the library and floored at a small positive value. The parameters minimize the mean closed-form Gaussian CRPS, starting from least squares, and quantiles are $\sinh(\mu+\sigma\Phi^{-1}(\tau))$.

\textit{Khani-inspired correction:} For each query, the correction is the mean error of the projections at the same exact lead whose targets ended in the preceding 24~h and whose final labels were published before the query~\cite{khani2015}; each target enters once. Residual quantiles complete the distribution.

\textit{LightGBM correction:} The point model regresses the outcome on the projection, previous and next targets of the same run, the centered five-target mean and standard deviation of that run, lead, time-of-day, day-of-week and month harmonics, realized prices over the preceding hour and day, realized volatility over the preceding day and week, and the latest admissible error. It uses the squared-error objective with 60 trees, 15 leaves, learning rate 0.05 and a minimum of 100 rows per leaf. Residuals are cross-fitted by delivery week: each week of the 90-day library is predicted by a model trained on the other weeks, and the 99 quantiles of the pooled out-of-fold residuals are added to the final full-library point prediction.

\textit{iQRA:} Isotonic quantile regression averaging~\cite{iqra2025} combines the current and preceding P5MIN projections and the matched PD projection with nonnegative coefficients and a free intercept at each of the 99 levels.

\textit{Cross-product IDR:} Tercile edges of the difference between the P5MIN projection and the matched PD projection are fixed per region and P5MIN lead on the October 2021--September 2022 warm-up, with linear quantiles and ties assigned to the upper class. IDR is refitted within each tercile on the same library.

\textit{Spike learners:} Both learners use HistGradientBoosting with 80 iterations, learning rate 0.05, 15 leaves, depth 4, a minimum of 100 rows per leaf and an $\ell_2$ penalty of 10, selected on development data; the development-selected weight of shrinkage toward the training event rate is zero. They refit at 00:00 AEST on the first day of each month on the preceding 90 days of label-gated data, capped deterministically at 100\,000 evenly spaced rows after a stable sort. The IDR comparator is the exceedance probability $1-F(300)$ of scalar IDR at each lead.

\section{Scenarios and Controllers}\label{app:scen}
\textit{Trajectory templates:} For each replan, a past day is eligible when its complete error trajectory over the replan's remaining targets ended before the decision-day midnight, contains no excluded interval, has finite outcomes and an admissible PD match for every PD slot, and has all labels published before the cutoff; the search covers the preceding 90 days. Forty eligible trajectories are drawn without replacement by a pseudo-random generator seeded by a fixed base seed, the region and the decision time.

\textit{Ranks and ties:} The Schaake rearrangement~\cite{clark2004} uses ordinal ranks of the template errors for each target, with ties kept in template order, so every marginal member is used once. The independent variant permutes the half-hour members of each slot with a generator seeded in the same way.

\textit{Common controller:} The two-stage controller is solved exactly on a 4000-interval state-of-charge grid by backward dynamic programming over the scenarios after a common first action; transitions connect grid nodes within the power limits, and among equal objective values the lowest destination energy is chosen. The mean-path policies use the same solver with the scenario array replaced by its column means. Perfect foresight solves the continuous mixed-integer program with CVXPY and HiGHS to proven optimality; its grid version uses the controller's dynamic program.

\textit{Multistage benchmark:} At each replan and half-hour stage, the 40 Schaake-arranged calibrated half-hour prices are sorted by stable ordinal rank into five groups of eight, and each group is represented by its mean price. For adjacent stages, the $5\times5$ matrix of rank-state transitions among the 40 trajectories receives a uniform pseudocount of one per row (one fifth per cell) and is normalized by row; because each state holds eight trajectories, the matrix is doubly stochastic and a uniform root keeps every stage marginal uniform. States with equal prices share the average of their outgoing rows. Backward recursion~\eqref{eq:nonanticipativity} over the same 4000-interval grid gives the value of each energy and state, with the expectation over the next state inside the maximum. At execution, the first action maximizes the expected value under the uniform root; the battery moves, and the next replan rebuilds the states from the newest admissible forecasts.

\textit{Run time:} Table~\ref{tab:runtime} reports the controller solve times per region-day (48 replans) on the 385 region-days of the quarterly subsample, on one thread.

\begin{table}[!tbp]
\caption{Controller Solve Time per Region-Day, Quarterly Subsample}\label{tab:runtime}
\centering\footnotesize
\begin{tabular}{@{}lrr@{}}\toprule
Policy & Median (s) & Maximum (s) \\\midrule
Mean-path policies 1, 2, 3, 8 and 14 & 0.20 & 1.46 \\
IDR two-stage RN (4) & 4.19 & 21.13 \\
Additive-error two-stage RN (9) & 4.27 & 22.62 \\
Multistage benchmark (19) & 1.10 & 5.11 \\
Perfect foresight, continuous & 0.10 & 1.53 \\
Perfect foresight, grid & 0.01 & 0.17 \\
\bottomrule\end{tabular}
\par\vspace{2pt}{\footnotesize Mean-path row: largest median and maximum among the five policies.}
\end{table}

\section{Practice Comparators}\label{app:practice}
\textit{CPR-adapted policies:} The buy and sell vectors follow~\cite{imannezhad2027}. Both revert to raw prices when the remaining raw half-hour path has standard deviation below 100~AUD/MWh and the mean historical slot standard deviation exceeds 200~AUD/MWh, recomputed over the remaining horizon. The adaptations are as follows: mixed P5MIN/PD inputs replace the midnight PD plan; historical vintages match the current decision clock, slot and product under the strict gates; libraries refresh at midnight with final-label admission; and the common battery, endpoints, cost, resolution and grid replace the original settings, without the single-cycle restriction. The two-stage variant adds centered empirical residuals of the same slot, integrated as 40 bracket means, to each vector and arranges both arrays with the IDR Schaake templates; its mean-path control uses the column means of the two arrays separately. Planning uses $f^{\mathrm s}_{s,j}d_{s,j}-f^{\mathrm b}_{s,j}c_{s,j}$, and settlement uses realized prices.

\textit{Native practice policies:} The native threshold rule of~\cite{imannezhad2027} is a dual-price optimization, which the adaptation solves once a day from a strict midnight PD plan with the CPR vectors from 28 days of same-midnight PD errors and at most one charge-to-discharge transition. It keeps one-way efficiency 0.92, 10--90\% energy bounds, zero degradation cost and no terminal constraint, with 100~MW, 30-minute actions and five-minute settlement. We start each day at 20\% of capacity and assign no value to energy left at midnight. The lagged wrapper holds 10\% of capacity above a 10\% floor; while the base plan is idle with no future charging, it releases that reserve, then borrows future scheduled discharge, when two of the latest three ended, publication-admitted five-minute prices exceed 85\% of a fixed reference of 16\,600~AUD/MWh, the market price cap from July 2023, kept fixed when the cap later changed, or, from 18:30, exceed the larger of 3000~AUD/MWh and the late-window CPR sell 95th percentile.

\textit{Lead-discount comparator:} Following the uncertainty discounting of~\cite{bhattacharjee2025}, the raw half-hour path is shrunk toward its mean with factor $0.90^\ell$ at lead index $\ell$; the factor was tuned on development days that are excluded from the development comparisons.

\section{Sensitivity Design and Results}\label{app:sens}
The quarterly subsample contains days 1--7 of January, April, July and October in each region and year (AEST; 77 days per region; missing days not replaced). Bracket counts of 80 and 160 pool adjacent groups of 160 brackets from the same CDF with the same mean, and fixed subranks of the same 40 templates refine ranks without new history. The cost and duration settings run policies 1--4, 8, 9, 14 and 20 and report the four primary contrasts other than multistage. Table~\ref{tab:sens} gives the results. On the same subsample, two-stage minus mean-path profit was $-7.43$ [$-20.64$, 4.30], $-7.45$ [$-20.83$, 4.47] and $-7.52$ [$-20.98$, 4.38] with 40, 80 and 160 brackets, and 80 and 160 brackets changed two-stage profit by $-0.02$ [$-0.42$, 0.40] and $-0.08$ [$-0.62$, 0.40] relative to 40. For the one-hour battery in NSW1 and SA1, the IDR mean path also earned 24.88~AUD/MW/day more than two-stage scheduling over the 1004 days.

\begin{table*}[!tp]
\caption{Sensitivity Contrasts (AUD/MW/day)}\label{tab:sens}
\centering\footnotesize\setlength{\tabcolsep}{3pt}
\begin{tabular}{@{}lccccc@{}}\toprule
Setting & IDR vs additive-error & IDR mean vs & IDR vs linear-quantile & IDR mean vs & Multistage vs \\
 & two-stage scenarios & raw projection & 99-level means & CPR-adapted mean & IDR mean \\\midrule
Quarterly, two-hour, $k=5$ & 55.82 [$-4.21$, 106.06] & $-4.89$ [$-70.09$, 38.64] & 14.45 [$-28.40$, 49.76] & 3.70 [$-42.43$, 44.49] & -- \\
Quarterly, two-hour, $k=0$ & 55.37 [$-2.62$, 103.87] & $-5.72$ [$-66.72$, 35.69] & 15.91 [$-30.96$, 52.69] & 19.28 [$-5.88$, 50.08] & -- \\
Quarterly, two-hour, $k=10$ & 65.26 [22.66, 106.82] & 6.12 [$-32.16$, 35.79] & 21.50 [0.11, 46.05] & 14.87 [$-10.81$, 45.59] & -- \\
Quarterly, four-hour, $k=5$ & 56.10 [26.74, 85.57] & $-8.46$ [$-40.08$, 22.51] & 21.37 [$-3.35$, 46.59] & $-9.02$ [$-54.48$, 38.71] & -- \\
One-hour, NSW1/SA1 & 47.63 [20.73, 73.54] & 11.91 [$-15.35$, 37.37] & $-6.91$ [$-29.66$, 14.57] & 4.46 [$-23.51$, 31.35] & $-5.39$ [$-12.89$, 0.85] \\
\bottomrule\end{tabular}
\par\vspace{2pt}{\footnotesize Quarterly rows: 77 days, five regions; one-hour row: 1004 days, NSW1 and SA1 weighted equally.}
\end{table*}

\section{Additional Results}\label{app:add}
\begin{figure*}[t]
\centering
\includegraphics[width=\textwidth]{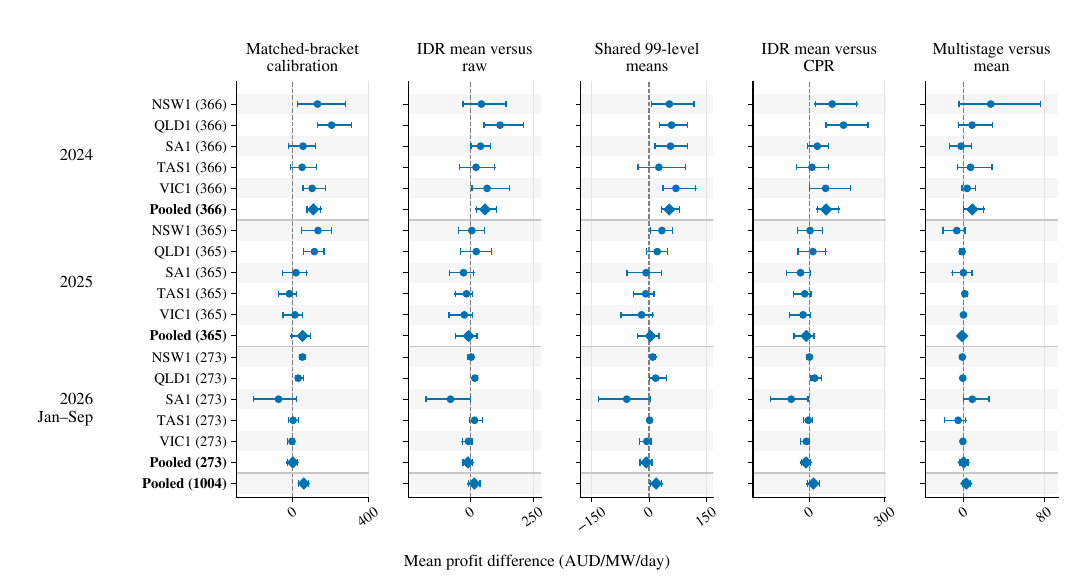}
\caption{Paired mean-profit differences of the five primary contrasts by region and year, two-hour battery, with 95\% pointwise intervals and day counts. Diamonds: five-region pooled estimates; the bottom, whole-period row gives the primary tests of Table~\ref{tab:decision-results}.}\label{fig:forest}
\end{figure*}

Fig.~\ref{fig:forest} shows the five primary decision contrasts by region and year.
The additional forecast results are absolute CRPS (Table~\ref{tab:abscrps}), short-lead CRPS gains (Table~\ref{tab:shortlead}) and the conditional bias of the raw projection by year (Table~\ref{tab:cbyear}). The additional scheduling results are regional and annual contrasts (Tables~\ref{tab:yearregion} and~\ref{tab:cvaryear}), policy contrasts and summaries (Tables~\ref{tab:decomp} and~\ref{tab:policies}), midnight optimism gaps (Table~\ref{tab:optimism}) and the region-day spike stratification (Table~\ref{tab:spike}). With the continuous perfect-foresight denominator, the capture of the IDR mean was 0.5952 against 0.5954 with the grid denominator, and the continuous-minus-grid solver gap was 0.18 [0.15, 0.22]~AUD/MW/day.

\begin{table}[!tbp]
\caption{Absolute CRPS (AUD/MWh), Five Regions Weighted Equally}\label{tab:abscrps}
\centering\footnotesize
\begin{tabular}{@{}lcc@{}}\toprule
Arm & P5MIN 5--50 min & PD 1--24 h \\\midrule
Raw projection & 41.71 & 107.79 \\
Additive errors & 38.19 & 101.03 \\
Level-binned errors & 36.76 & 89.04 \\
Linear quantiles & 30.58 & 44.55 \\
Gaussian EMOS & 33.13 & 54.98 \\
Khani-inspired & 50.77 & 158.46 \\
LightGBM correction & 36.06 & 43.51 \\
Vintage iQRA & 28.55 & -- \\
Cross-product IDR & 25.72 & -- \\
IDR & 25.73 & 31.98 \\
Smoothed IDR & 25.72 & 31.92 \\
\bottomrule\end{tabular}
\par\vspace{2pt}{\footnotesize 99-level CRPS; daily means pooled over leads by pairs, averaged over days and regions.}
\end{table}

\begin{table}[!tbp]
\caption{Relative CRPS Gain of IDR at Short Leads (\%)}\label{tab:shortlead}
\centering\footnotesize\setlength{\tabcolsep}{4pt}
\begin{tabular}{@{}lcccc@{}}\toprule
 & \multicolumn{3}{c}{P5MIN} & PD \\
Baseline & 5 min & 15 min & 30 min & 1 h \\\midrule
Raw projection & 21.3 & 25.6 & 33.6 & 27.2 \\
Additive errors & 13.0 & 17.8 & 26.8 & 18.0 \\
Level-binned errors & 10.6 & 15.6 & 24.4 & 16.2 \\
Linear quantiles & 4.9 & 9.0 & 14.8 & 8.2 \\
Gaussian EMOS & 10.1 & 13.9 & 20.3 & 12.8 \\
Khani-inspired & 30.8 & 34.5 & 42.2 & 36.1 \\
LightGBM correction & 31.9 & 30.5 & 27.3 & 18.3 \\
Vintage iQRA & 3.1 & 7.5 & 10.3 & -- \\
\bottomrule\end{tabular}
\par\vspace{2pt}{\footnotesize Equal-region mean of regional gains $100(1-L_{\mathrm{IDR}}/L_b)$.}
\end{table}

\begin{table*}[!tp]
\caption{Primary Decision Contrasts by Year and Region (AUD/MW/day)}\label{tab:yearregion}
\centering\scriptsize\setlength{\tabcolsep}{3pt}
\begin{tabular}{@{}lcccccccc@{}}\toprule
Contrast & 2024 & 2025 & 2026 & NSW1 & QLD1 & SA1 & TAS1 & VIC1 \\\midrule
IDR vs additive-error & 109.36 & 52.77 & 1.47 & 110.94 & 125.32 & 6.55 & 12.98 & 41.46 \\
\quad two-stage scenarios & [76.60, 149.34] & [$-7.07$, 92.79] & [$-26.60$, 24.71] & [59.52, 170.33] & [89.21, 169.01] & [$-44.44$, 50.31] & [$-17.08$, 45.53] & [10.23, 73.93] \\
IDR mean vs & 58.55 & $-7.29$ & $-9.58$ & 19.09 & 56.73 & $-16.45$ & 7.38 & 13.67 \\
\quad raw projection & [24.24, 103.88] & [$-58.42$, 26.18] & [$-29.63$, 8.20] & [$-15.81$, 58.00] & [22.69, 96.88] & [$-52.90$, 14.96] & [$-22.00$, 38.54] & [$-19.51$, 50.86] \\
IDR vs linear-quantile & 52.70 & 3.76 & $-7.19$ & 34.17 & 33.82 & 1.71 & 6.50 & 16.93 \\
\quad 99-level means & [32.79, 79.29] & [$-29.91$, 25.68] & [$-23.57$, 7.77] & [13.78, 59.26] & [16.95, 53.02] & [$-29.01$, 30.84] & [$-15.82$, 33.98] & [$-8.09$, 41.88] \\
IDR mean vs & 66.16 & $-12.78$ & $-13.69$ & 33.82 & 59.90 & $-21.32$ & $-4.53$ & 10.89 \\
\quad CPR-adapted mean & [31.03, 116.72] & [$-61.96$, 18.18] & [$-31.91$, 2.51] & [1.15, 73.20] & [24.49, 100.45] & [$-55.17$, 7.78] & [$-32.04$, 22.73] & [$-22.25$, 50.79] \\
Multistage vs & 8.55 & $-1.56$ & $-0.01$ & 6.90 & 2.21 & 1.27 & 1.38 & 0.99 \\
\quad IDR mean & [$-0.12$, 19.84] & [$-5.26$, 0.97] & [$-3.76$, 4.15] & [$-6.10$, 25.26] & [$-2.74$, 9.82] & [$-5.35$, 8.63] & [$-5.46$, 10.05] & [$-1.06$, 4.08] \\
\bottomrule\end{tabular}
\par\vspace{2pt}{\footnotesize Year columns: five regions weighted equally (366, 365 and 273 days; 2026 covers January--September). Region columns: 1004 days.}
\end{table*}

\begin{table}[!tbp]
\caption{Lower-CVaR(5\%) Differences by Year (AUD/MW/day)}\label{tab:cvaryear}
\centering\scriptsize\setlength{\tabcolsep}{2pt}
\begin{tabular}{@{}lccc@{}}\toprule
Contrast & 2024 & 2025 & 2026 \\\midrule
IDR vs additive-error & 230.47 & 71.09 & 97.03 \\
\quad two-stage scenarios & [$-34.80$, 666.75] & [52.21, 90.29] & [26.15, 229.70] \\
IDR mean vs raw & 261.01 & $-13.19$ & 58.39 \\
\quad projection & [27.69, 692.48] & [$-35.38$, 11.89] & [0.09, 163.60] \\
IDR vs linear-quantile & 201.06 & 6.03 & 14.93 \\
\quad 99-level means & [$-13.49$, 600.99] & [$-19.86$, 34.99] & [$-40.49$, 82.56] \\
IDR mean vs CPR- & 175.49 & $-21.16$ & 24.32 \\
\quad adapted mean & [$-39.11$, 549.74] & [$-44.91$, 4.03] & [$-9.00$, 78.67] \\
Multistage vs & 4.06 & 15.89 & 4.27 \\
\quad IDR mean & [$-11.14$, 20.75] & [$-5.50$, 37.72] & [0.81, 7.96] \\
\bottomrule\end{tabular}
\par\vspace{2pt}{\footnotesize Positive values mean a less severe lower tail. Lower CVaR is computed per region and then averaged (Appendix~\ref{app:formulas}).}
\end{table}

\begin{table}[!tbp]
\caption{Policy Contrasts (AUD/MW/day)}\label{tab:decomp}
\centering\scriptsize\setlength{\tabcolsep}{3pt}
\begin{tabular}{@{}lcc@{}}\toprule
Candidate minus baseline & Mean profit & Lower CVaR(5\%) \\\midrule
Multistage minus & 20.96 & 12.00 \\
\quad IDR two-stage RN & [10.71, 34.50] & [$-7.43$, 40.85] \\
IDR mean minus & 16.08 & 105.63 \\
\quad raw projection & [$-7.95$, 38.61] & [8.78, 277.91] \\
IDR two-stage RN minus & $-18.41$ & $-3.21$ \\
\quad IDR mean & [$-30.93$, $-8.48$] & [$-31.28$, 20.15] \\
IDR CVaR minus RN, & $-6.62$ & 6.71 \\
\quad Schaake & [$-14.81$, $-0.25$] & [$-10.68$, 26.85] \\
Schaake minus & 9.65 & $-0.94$ \\
\quad independent, RN & [2.97, 18.12] & [$-12.55$, 15.38] \\
Schaake minus & 2.55 & $-8.51$ \\
\quad independent, CVaR & [$-0.79$, 6.52] & [$-24.47$, 7.92] \\
Additive mean minus & $-52.81$ & $-63.33$ \\
\quad raw projection & [$-64.73$, $-42.90$] & [$-121.88$, $-14.02$] \\
Additive two-stage minus & $-8.96$ & 38.85 \\
\quad additive mean & [$-17.19$, 0.24] & [$-15.80$, 97.01] \\
Historical-trajectory & $-93.30$ & $-116.77$ \\
\quad minus raw projection & [$-110.20$, $-77.99$] & [$-167.22$, $-71.00$] \\
Matched minus & 31.52 & 92.29 \\
\quad historical-trajectory & [21.80, 42.33] & [53.81, 136.82] \\
\bottomrule\end{tabular}
\par\vspace{2pt}{\footnotesize Additive: matched-bracket additive-error policies 9 and 10; historical-trajectory: policy 11, both two-stage RN in the last row.}
\end{table}

\begin{table*}[!tp]
\caption{Policy Summary, Two-Hour Battery, Five Regions, 1004 Days}\label{tab:policies}
\centering\footnotesize\setlength{\tabcolsep}{4pt}
\begin{tabular}{@{}rlccccc@{}}\toprule
 & & Mean profit & Lower CVaR(5\%) & Capture & Throughput & Cycles \\
No. & Policy & (AUD/MW/day) & (AUD/MW/day) & (\%) & (MWh/MW/day) & per day \\\midrule
1 & Raw projection & 314.17 [245.20, 401.48] & $-211.17$ & 56.6 & 7.59 & 1.89 \\
2 & IDR mean & 330.26 [263.28, 415.83] & $-105.54$ & 59.5 & 7.33 & 1.83 \\
3 & IDR 99-level mean & 331.51 [264.42, 416.85] & $-123.41$ & 59.7 & 7.25 & 1.81 \\
4 & IDR two-stage RN, Schaake & 311.85 [250.59, 388.46] & $-108.75$ & 56.2 & 6.81 & 1.70 \\
5 & IDR two-stage RN, independent & 302.20 [245.22, 373.15] & $-107.81$ & 54.5 & 6.60 & 1.64 \\
6 & IDR two-stage CVaR, Schaake & 305.23 [247.61, 375.99] & $-102.04$ & 55.0 & 6.39 & 1.59 \\
7 & IDR two-stage CVaR, independent & 302.68 [245.93, 372.17] & $-93.54$ & 54.6 & 6.33 & 1.58 \\
8 & Linear-quantile mean & 312.89 [244.03, 400.59] & $-195.90$ & 56.4 & 6.57 & 1.64 \\
9 & Additive errors, two-stage RN & 252.40 [184.24, 337.97] & $-235.65$ & 45.5 & 7.72 & 1.92 \\
10 & Additive errors, mean & 261.36 [195.63, 343.37] & $-274.50$ & 47.1 & 7.19 & 1.79 \\
11 & Historical-trajectory errors, two-stage RN & 220.88 [154.92, 303.43] & $-327.94$ & 39.8 & 8.95 & 2.23 \\
12 & Level-binned mean & 247.14 [186.67, 322.98] & $-371.00$ & 44.5 & 7.60 & 1.89 \\
13 & Khani-inspired correction & 283.33 [217.52, 367.38] & $-256.45$ & 51.1 & 7.60 & 1.89 \\
14 & CPR-adapted mean & 314.51 [247.50, 398.96] & $-166.97$ & 56.7 & 7.01 & 1.75 \\
15 & CPR-adapted two-stage RN & 302.72 [235.80, 387.29] & $-173.04$ & 54.6 & 6.79 & 1.69 \\
16 & Native threshold plan & 266.22 [214.45, 332.44] & $-59.53$ & -- & 2.94 & 0.74 \\
17 & Native threshold plan with wrapper & 253.19 [199.54, 320.71] & $-71.55$ & -- & 2.76 & 0.69 \\
18 & Lead-discount raw projection & 309.25 [240.71, 395.45] & $-180.23$ & 55.7 & 6.58 & 1.64 \\
19 & Multistage benchmark & 332.81 [264.63, 420.01] & $-96.75$ & 60.0 & 7.19 & 1.79 \\
20 & Perfect foresight & 554.85 [456.18, 678.18] & 46.33 & 100.0 & 8.04 & 2.00 \\
\bottomrule\end{tabular}
\par\vspace{2pt}{\footnotesize Throughput: grid-side charge plus discharge energy. Cycles: equivalent full cycles, internal energy throughput divided by twice the capacity. Native policies use their own physical settings.}
\end{table*}

\begin{table}[!tbp]
\caption{Midnight Optimism Gaps of Two-Stage Policies (AUD/MW/day)}\label{tab:optimism}
\centering\footnotesize\setlength{\tabcolsep}{3pt}
\begin{tabular}{@{}lcc@{}}\toprule
 & Planned-objective & Expected-profit \\
Policy & gap & gap \\\midrule
4 IDR RN, Schaake & 303.41 [240.93, 365.28] & 303.41 \\
5 IDR RN, independent & 451.87 [389.65, 518.77] & 451.87 \\
6 IDR CVaR, Schaake & 435.93 [375.77, 501.38] & 309.92 \\
7 IDR CVaR, independent & 658.62 [591.93, 733.55] & 451.28 \\
9 Additive errors, RN & 3462.38 [3010.10, 3989.51] & 3462.38 \\
11 Historical trajectory, RN & 3271.82 [2848.69, 3768.00] & 3271.82 \\
15 CPR-adapted, RN & 1935.25 [1546.45, 2392.86] & 1935.25 \\
\bottomrule\end{tabular}
\par\vspace{2pt}{\footnotesize Midnight planned objective, or its expected-profit part, minus the profit realized over the day.}
\end{table}

\begin{table*}[!tp]
\caption{Region-Day Spike Stratification of Mean-Path Differences}\label{tab:spike}
\centering\scriptsize\setlength{\tabcolsep}{3.5pt}
\begin{tabular}{@{}llrrrrrrrrrrrr@{}}\toprule
 & & \multicolumn{4}{c}{Region-days} & \multicolumn{4}{c}{IDR mean vs raw projection} & \multicolumn{4}{c}{IDR mean vs CPR-adapted mean} \\\cmidrule(lr){3-6}\cmidrule(lr){7-10}\cmidrule(l){11-14}
Threshold & Stratum & All & 2024 & 2025 & 2026 & All & 2024 & 2025 & 2026 & All & 2024 & 2025 & 2026 \\\midrule
300 & Spike & 1340 & 733 & 488 & 119 & 39.37 & 124.87 & $-41.55$ & $-155.50$ & 48.14 & 145.80 & $-50.14$ & $-150.43$ \\
 & Other & 3680 & 1097 & 1337 & 1246 & 7.61 & 14.23 & 5.21 & 4.35 & 3.96 & 12.94 & 0.86 & $-0.63$ \\
1000 & Spike & 272 & 155 & 89 & 28 & 99.11 & 468.81 & $-293.14$ & $-700.69$ & 148.55 & 566.01 & $-322.95$ & $-663.72$ \\
 & Other & 4748 & 1675 & 1736 & 1337 & 11.33 & 20.58 & 7.36 & 4.89 & 8.14 & 19.90 & 3.12 & $-0.07$ \\
5000 & Spike & 168 & 94 & 55 & 19 & 144.93 & 732.82 & $-484.64$ & $-941.16$ & 206.90 & 876.85 & $-560.48$ & $-886.23$ \\
 & Other & 4852 & 1736 & 1770 & 1346 & 11.62 & 22.04 & 7.54 & 3.57 & 9.13 & 22.26 & 4.24 & $-1.37$ \\
\bottomrule\end{tabular}
\par\vspace{2pt}{\footnotesize Spike region-day: a settled five-minute price in that region above the threshold (AUD/MWh). Means: AUD/MW/day per region-day; 2026 covers January--September. Spike region-days contributed 65.3, 33.4 and 30.2\% of the full-period difference from the raw projection at the three thresholds and 81.6, 51.1 and 44.0\% of that from the CPR-adapted mean.}
\end{table*}

\begin{table}[!tbp]
\caption{Conditional Mean of the Settled Price by Year (AUD/MWh)}\label{tab:cbyear}
\centering\scriptsize\setlength{\tabcolsep}{4pt}
\begin{tabular}{@{}llccc@{}}\toprule
 & & \multicolumn{3}{c}{Raw projection (AUD/MWh)} \\\cmidrule(l){3-5}
Lead & Year & 300 & 1000 & 10\,000 \\\midrule
P5MIN 5 min & 2024 & 298 (15993) & 1839 (340) & 5898 (260) \\
 & 2025 & 273 (7910) & 845 (417) & 5858 (395) \\
 & 2026 & 300 (1607) & 2154 (90) & 6596 (61) \\
P5MIN 50 min & 2024 & 284 (18366) & 825 (839) & 1510 (556) \\
 & 2025 & 243 (9630) & 570 (795) & 2898 (634) \\
 & 2026 & 269 (2007) & 1360 (99) & 2208 (69) \\
PD 1 h & 2024 & 289 (2807) & 1622 (78) & 3213 (46) \\
 & 2025 & 296 (1268) & 966 (84) & 5680 (56) \\
 & 2026 & 353 (217) & 1403 (7) & 3063 (12) \\
PD 24 h & 2024 & 239 (4510) & 452 (279) & 828 (119) \\
 & 2025 & 180 (2248) & 485 (262) & 1348 (97) \\
 & 2026 & 181 (638) & 1221 (77) & 1221 (36) \\
\bottomrule\end{tabular}
\par\vspace{2pt}{\footnotesize Increasing isotonic regression of the settled price on the raw projection, fitted separately by delivery year on the projection--price pairs pooled over five regions, as for Fig.~\ref{fig:bias}. In parentheses: pairs in the grid bin of Fig.~\ref{fig:bias} around each projection. 2026 covers January--September.}
\end{table}

\section{New Zealand Design and Results}\label{app:nz}
Short and long price-responsive schedules (PRSS, PRSL) at OTA2201, HAY2201, BEN2201, ISL2201 and WKM2201 are evaluated in NZD/MWh for January 2023--December 2024~\cite{eaForecast,eaPRSS,eaPRSL,eaWits,emiFinal}, with libraries and thresholds from data after the November 1, 2022 start of real-time pricing. The transferable arms are IDR, smoothed IDR, additive errors, level-binned errors, linear quantiles, Gaussian EMOS and PRSS/PRSL-vintage iQRA. Lead runs from availability to target start, and contrasts weight product-specific lead groups equally: PRSS 0--1, 1--2 and 2--4~h, and PRSL 4--8, 8--16, 16--24 and 24--36~h, with PRSL 0--4~h reported separately. Availability is set to 300~s after the model run and must precede target start; a final price for trading date $d$ enters libraries from $d+7$.

Of the 731 days, 694 are common to all nodes, arms and primary lead groups for PRSS and 721 for PRSL; the 37 PRSS exclusions comprise 20 days in 2023 and 17 in 2024, 11 of them in August 2024, and the 10 PRSL exclusions all fall in 2023.

Intervals resample moving blocks of 7, 14 and 28 consecutive common days, with 10\,000 draws and all nodes resampled jointly (Table~\ref{tab:nzgain}).

Table~\ref{tab:nzcrps} gives the mean CRPS by lead group and year and Table~\ref{tab:nzmonth} the monthly CRPS of IDR and linear quantiles in 2024. In 2023 IDR scored 18.98~NZD/MWh for PRSS against 18.11--18.90 for the non-IDR arms and was best for PRSL (24.97 against 25.29--26.63); in 2024 it scored 26.56 against 22.39--23.32 for PRSS and 40.53 against 31.58--36.47 for PRSL. July--September 2024 accounted for 86.6\% (PRSS) and 98.9\% (PRSL) of IDR's 2024 excess CRPS over linear quantiles (August alone 53.5\% and 82.6\%), and in the other months of 2024 the two differed by 3.4\% and 0.5\%. In August 2024 the linear-quantile CRPS was 2.3 (PRSS) and 2.9 (PRSL) times its level in the months outside July--September. Table~\ref{tab:nzout} counts outcomes outside the label range of the IDR training library: 0.59\% (PRSS) and 0.58\% (PRSL) of scored targets fell outside the range, 76\% and 78\% of them below the library minimum, and the most outcomes above the library maximum occurred in May 2023 and May 2024.

\begin{table*}[!tp]
\caption{Relative CRPS Gain of IDR in New Zealand (\%)}\label{tab:nzgain}
\centering\scriptsize\setlength{\tabcolsep}{3pt}
\begin{tabular}{@{}llcccc@{}}\toprule
 & & & \multicolumn{3}{c}{Block length (days)} \\\cmidrule(l){4-6}
Product & Comparator & Gain & 7 & 14 & 28 \\\midrule
PRSS, 0--4 h & Smoothed IDR & $-0.49$ & [$-1.01$, $-0.08$] & [$-1.08$, $-0.04$] & [$-1.12$, 0.01] \\
 & Additive errors & $-10.59$ & [$-22.25$, $-2.32$] & [$-23.52$, $-1.59$] & [$-23.86$, $-0.60$] \\
 & Level-binned errors & $-10.78$ & [$-22.44$, $-2.64$] & [$-23.62$, $-2.00$] & [$-24.04$, $-1.32$] \\
 & Linear quantiles & $-11.05$ & [$-22.57$, $-3.11$] & [$-23.79$, $-2.42$] & [$-23.91$, $-1.64$] \\
 & Gaussian EMOS & $-7.94$ & [$-18.75$, $-0.30$] & [$-20.07$, 0.53] & [$-20.60$, 1.42] \\
 & Vintage iQRA & $-12.55$ & [$-24.13$, $-4.42$] & [$-25.44$, $-3.71$] & [$-25.58$, $-2.98$] \\
\addlinespace[2pt]
PRSL, 4--36 h & Smoothed IDR & $-0.95$ & [$-2.00$, $-0.12$] & [$-2.06$, $-0.07$] & [$-2.06$, $-0.03$] \\
 & Additive errors & $-11.99$ & [$-36.00$, 2.91] & [$-37.69$, 4.17] & [$-37.51$, 5.52] \\
 & Level-binned errors & $-14.63$ & [$-39.13$, 0.38] & [$-41.15$, 1.39] & [$-40.65$, 2.66] \\
 & Linear quantiles & $-13.15$ & [$-34.21$, 0.00] & [$-35.59$, 0.80] & [$-35.37$, 1.72] \\
 & Gaussian EMOS & $-4.96$ & [$-18.58$, 4.54] & [$-18.91$, 5.57] & [$-18.56$, 6.45] \\
 & Vintage iQRA & $-15.02$ & [$-36.78$, $-1.45$] & [$-38.35$, $-0.52$] & [$-38.16$, 0.39] \\
\bottomrule\end{tabular}
\par\vspace{2pt}{\footnotesize Gain $100(1-\mathcal L_{\mathrm{IDR}}/\mathcal L_b)$ per node, five nodes weighted equally; 694 PRSS and 721 PRSL common days, January 2023--December 2024. Brackets: 95\% percentile intervals from 10\,000 draws of moving blocks over the sequence of common days.}
\end{table*}

\begin{table*}[!tp]
\caption{Mean CRPS in New Zealand by Lead Group and Year (NZD/MWh)}\label{tab:nzcrps}
\centering\footnotesize\setlength{\tabcolsep}{4pt}
\begin{tabular}{@{}llrccccccc@{}}\toprule
Lead group & Period & Days & IDR & Smoothed IDR & Additive & Level-binned & Linear quantiles & Gaussian EMOS & Vintage iQRA \\\midrule
PRSS, 0--4 h & 2023 & 345 & 18.98 & 18.96 & 18.39 & 18.26 & 18.34 & 18.90 & 18.11 \\
 & 2024 & 349 & 26.56 & 26.36 & 22.83 & 22.89 & 22.71 & 23.32 & 22.39 \\
 & All & 694 & 22.79 & 22.68 & 20.62 & 20.59 & 20.54 & 21.13 & 20.26 \\
\addlinespace[2pt]
PRSS, 0--1 h & 2023 & 352 & 16.23 & 16.17 & 15.66 & 15.60 & 15.70 & 16.28 & 15.56 \\
 & 2024 & 351 & 23.18 & 22.99 & 19.13 & 19.22 & 18.99 & 19.63 & 18.97 \\
 & All & 703 & 19.70 & 19.58 & 17.39 & 17.40 & 17.34 & 17.95 & 17.26 \\
\addlinespace[2pt]
PRSS, 1--2 h & 2023 & 352 & 19.18 & 19.19 & 18.60 & 18.49 & 18.55 & 19.08 & 18.34 \\
 & 2024 & 351 & 27.34 & 27.13 & 23.88 & 23.96 & 23.79 & 24.14 & 23.10 \\
 & All & 703 & 23.26 & 23.15 & 21.24 & 21.22 & 21.17 & 21.60 & 20.72 \\
\addlinespace[2pt]
PRSS, 2--4 h & 2023 & 345 & 21.41 & 21.41 & 20.82 & 20.59 & 20.66 & 21.26 & 20.35 \\
 & 2024 & 349 & 29.10 & 28.88 & 25.45 & 25.45 & 25.33 & 26.17 & 25.08 \\
 & All & 694 & 25.28 & 25.17 & 23.15 & 23.03 & 23.01 & 23.73 & 22.73 \\
\addlinespace[2pt]
PRSL, 4--36 h & 2023 & 355 & 24.97 & 24.97 & 26.63 & 25.71 & 25.58 & 26.03 & 25.29 \\
 & 2024 & 366 & 40.53 & 39.92 & 32.03 & 31.58 & 32.44 & 36.47 & 31.80 \\
 & All & 721 & 32.87 & 32.56 & 29.37 & 28.69 & 29.06 & 31.33 & 28.60 \\
\addlinespace[2pt]
PRSL, 4--8 h & 2023 & 357 & 22.39 & 22.39 & 22.18 & 21.89 & 22.01 & 22.51 & 21.78 \\
 & 2024 & 366 & 38.96 & 38.36 & 28.56 & 28.26 & 28.49 & 30.41 & 27.98 \\
 & All & 723 & 30.78 & 30.47 & 25.41 & 25.12 & 25.29 & 26.51 & 24.92 \\
\addlinespace[2pt]
PRSL, 8--16 h & 2023 & 360 & 24.03 & 24.03 & 24.26 & 23.70 & 23.95 & 24.52 & 23.43 \\
 & 2024 & 366 & 40.41 & 39.78 & 30.08 & 29.69 & 30.11 & 31.51 & 29.42 \\
 & All & 726 & 32.29 & 31.97 & 27.19 & 26.72 & 27.05 & 28.04 & 26.45 \\
\addlinespace[2pt]
PRSL, 16--24 h & 2023 & 360 & 25.66 & 25.65 & 26.95 & 25.97 & 26.13 & 26.87 & 25.90 \\
 & 2024 & 366 & 40.07 & 39.42 & 32.78 & 32.32 & 33.22 & 38.43 & 32.86 \\
 & All & 726 & 32.92 & 32.59 & 29.89 & 29.17 & 29.71 & 32.70 & 29.41 \\
\addlinespace[2pt]
PRSL, 24--36 h & 2023 & 358 & 28.01 & 28.01 & 33.39 & 31.45 & 30.46 & 30.41 & 30.23 \\
 & 2024 & 366 & 42.67 & 42.14 & 36.71 & 36.05 & 37.95 & 45.53 & 36.96 \\
 & All & 724 & 35.42 & 35.15 & 35.07 & 33.78 & 34.25 & 38.05 & 33.63 \\
\addlinespace[2pt]
PRSL, 0--4 h$^\ast$ & 2023 & 349 & 22.12 & 22.06 & 22.22 & 21.99 & 21.90 & 22.17 & 21.67 \\
 & 2024 & 349 & 39.87 & 37.50 & 29.35 & 29.22 & 29.28 & 29.86 & 28.95 \\
 & All & 698 & 31.00 & 29.78 & 25.78 & 25.60 & 25.59 & 26.01 & 25.31 \\
\bottomrule\end{tabular}
\par\vspace{2pt}{\footnotesize Raw-price CRPS at 99 levels, five nodes weighted equally; target periods, lead groups and days weighted equally. Days: common days of all nodes and arms. $^\ast$Structurally feasible target periods only.}
\end{table*}

\begin{table}[!tbp]
\caption{Mean CRPS of IDR and Linear Quantiles by Month, New Zealand, 2024 (NZD/MWh)}\label{tab:nzmonth}
\centering\scriptsize\setlength{\tabcolsep}{3pt}
\begin{tabular}{@{}lcccccc@{}}\toprule
 & \multicolumn{3}{c}{PRSS, 0--4 h} & \multicolumn{3}{c}{PRSL, 4--36 h} \\\cmidrule(lr){2-4}\cmidrule(l){5-7}
Month & IDR & Linear q. & Share (\%) & IDR & Linear q. & Share (\%) \\\midrule
Jan & 23.70 & 21.68 & 4.7 & 30.61 & 29.65 & 1.0 \\
Feb & 22.76 & 22.41 & 0.7 & 31.54 & 31.55 & 0.0 \\
Mar & 20.87 & 20.61 & 0.6 & 28.88 & 28.20 & 0.7 \\
Apr & 19.17 & 19.12 & 0.1 & 25.90 & 25.48 & 0.4 \\
May & 43.85 & 45.54 & $-3.8$ & 49.14 & 51.56 & $-2.5$ \\
Jun & 20.05 & 16.21 & 8.3 & 22.94 & 21.33 & 1.6 \\
Jul & 42.69 & 34.06 & 19.9 & 55.98 & 46.97 & 9.4 \\
Aug & 81.92 & 45.93 & 53.5 & 153.34 & 74.51 & 82.6 \\
Sep & 27.82 & 21.92 & 13.2 & 40.88 & 34.12 & 6.9 \\
Oct & 11.86 & 11.46 & 0.9 & 17.13 & 17.60 & $-0.5$ \\
Nov & 10.02 & 10.58 & $-1.2$ & 12.81 & 13.27 & $-0.5$ \\
Dec & 11.53 & 10.19 & 3.1 & 14.66 & 13.88 & 0.8 \\
\bottomrule\end{tabular}
\par\vspace{2pt}{\footnotesize Daily scores on the common days; nodes and lead groups weighted equally. Share: the month's part of IDR's 2024 excess CRPS over linear quantiles.}
\end{table}

\begin{table}[!tbp]
\caption{New Zealand Outcomes Outside the IDR Library Range (\% of Scored Targets)}\label{tab:nzout}
\centering\footnotesize\setlength{\tabcolsep}{4pt}
\begin{tabular}{@{}lcccc@{}}\toprule
 & \multicolumn{2}{c}{PRSS, 0--4 h} & \multicolumn{2}{c}{PRSL, 4--36 h} \\\cmidrule(lr){2-3}\cmidrule(l){4-5}
Period & Above & Below & Above & Below \\\midrule
All months & 0.14 & 0.45 & 0.13 & 0.45 \\
May 2023 & 1.05 & 0.09 & 0.96 & 0.08 \\
September 2023 & 0.00 & 2.94 & 0.00 & 2.84 \\
January 2024 & 0.27 & 0.62 & 0.27 & 0.59 \\
May 2024 & 1.19 & 0.00 & 1.20 & 0.00 \\
August 2024 & 0.00 & 3.29 & 0.00 & 2.23 \\
September 2024 & 0.07 & 4.22 & 0.07 & 4.37 \\
\bottomrule\end{tabular}
\par\vspace{2pt}{\footnotesize Share of scored targets on the common days whose settled price was above the largest or below the smallest label of the library used for that target; primary lead groups pooled by target counts. Listed months: all with more than 0.5\% of targets outside the range in either product.}
\end{table}

\section{Aggregation Formulas}\label{app:formulas}
For policy $p$, region $r$ and $n$ common days with sorted daily profits $\pi_{(1),r,p}\le\cdots\le\pi_{(n),r,p}$,
\begin{align}
C_{r,p}&=\sum_{k=1}^{n}w_k\,\pi_{(k),r,p},\qquad C_p=\frac15\sum_r C_{r,p},\\
w_k&=\frac{\min\{\max(0.05n-k+1,0),1\}}{0.05n},\\
\kappa_p&=\frac{\sum_{r,d}\pi_{d,r,p}}{\sum_{r,d}\pi_{d,r,\mathrm{PF}}},
\end{align}
where $C_p$ is the lower CVaR(5\%) and $\kappa_p$ the perfect-foresight capture. A lower-CVaR contrast is $C_{\text{candidate}}-C_{\text{baseline}}$. Each bootstrap draw recomputes the regional tails before averaging.
\clearpage
\section*{Acknowledgment}
During the preparation of this work, the authors used Claude and ChatGPT to assist with polishing, coding and editing. After using these tools, the authors reviewed and edited the content as needed and take full responsibility for the content of the publication.
\bibliographystyle{IEEEtran}
\bibliography{refs}

\begin{thebibliography}{10}
\providecommand{\url}[1]{#1}
\csname url@samestyle\endcsname
\providecommand{\newblock}{\relax}
\providecommand{\bibinfo}[2]{#2}
\providecommand{\BIBentrySTDinterwordspacing}{\spaceskip=0pt\relax}
\providecommand{\BIBentryALTinterwordstretchfactor}{4}
\providecommand{\BIBentryALTinterwordspacing}{\spaceskip=\fontdimen2\font plus
\BIBentryALTinterwordstretchfactor\fontdimen3\font minus
  \fontdimen4\font\relax}
\providecommand{\BIBforeignlanguage}[2]{{%
\expandafter\ifx\csname l@#1\endcsname\relax
\typeout{** WARNING: IEEEtran.bst: No hyphenation pattern has been}%
\typeout{** loaded for the language `#1'. Using the pattern for}%
\typeout{** the default language instead.}%
\else
\language=\csname l@#1\endcsname
\fi
#2}}
\providecommand{\BIBdecl}{\relax}
\BIBdecl

\bibitem{aemoP5Data}
\BIBentryALTinterwordspacing
{Australian Energy Market Operator}, ``{MMS Data Model Report:
  P5MIN\_REGIONSOLUTION},'' n.d., accessed 30 October 2026. [Online].
  Available:
  \url{https://visualisations.aemo.com.au/aemo/nemweb/mmsdatamodelreport/electricity/mms%20data%20model%20report_files/MMS_240.htm}
\BIBentrySTDinterwordspacing

\bibitem{aemoPDData}
\BIBentryALTinterwordspacing
------, ``{MMS Data Model Report: PREDISPATCHPRICE},'' n.d., accessed 30
  October 2026. [Online]. Available:
  \url{https://visualisations.aemo.com.au/aemo/nemweb/mmsdatamodelreport/electricity/mms%20data%20model%20report_files/MMS_276.htm}
\BIBentrySTDinterwordspacing

\bibitem{prakash2025}
A.~Prakash, A.~Bruce, and I.~MacGill, ``The scheduling role of future pricing
  information in electricity markets with rising deployments of energy storage:
  An {Australian National Electricity Market} case study,'' \emph{Energy
  Economics}, vol. 142, 2025, {Art. no.} 108191.
  doi:10.1016/j.eneco.2025.108191.

\bibitem{khani2015}
H.~Khani and M.~R. {Dadash Zadeh}, ``Online adaptive real-time optimal dispatch
  of privately owned energy storage systems using public-domain electricity
  market prices,'' \emph{IEEE Transactions on Power Systems}, vol.~30, no.~2,
  pp. 930--938, 2015, doi:10.1109/TPWRS.2014.2336753.

\bibitem{fabre2025}
\BIBentryALTinterwordspacing
A.~M.~F. Fabre, ``Optimising battery energy storage system trading via energy
  market operator price forecast,'' Master's thesis, University of Oxford,
  2025, doi:10.48550/arXiv.2510.03657. [Online]. Available:
  \url{https://arxiv.org/html/2510.03657v1}
\BIBentrySTDinterwordspacing

\bibitem{imannezhad2027}
P.~Imannezhad, M.~Soederberg, N.~Todorova, and P.~Wild, ``Risk-aware battery
  arbitrage optimization using quantile-based price forecast error
  adjustment,'' \emph{Applied Energy}, vol. 427, 2027, {Art. no.} 128794.
  doi:10.1016/j.apenergy.2026.128794.

\bibitem{cornell2024}
C.~Cornell, N.~T. Dinh, and S.~A. Pourmousavi, ``A probabilistic forecast
  methodology for volatile electricity prices in the {Australian National
  Electricity Market},'' \emph{International Journal of Forecasting}, vol.~40,
  no.~4, pp. 1421--1437, 2024, doi:10.1016/j.ijforecast.2023.12.003.

\bibitem{sinclair2026}
M.~Sinclair, A.~J. Shepley, and F.~Hajati, ``Learning the grid: Transformer
  architectures for electricity price forecasting in the {Australian} national
  market,'' \emph{Applied Sciences}, vol.~16, no.~1, 2026, {Art. no.} 75.
  doi:10.3390/app16010075.

\bibitem{wang2026}
X.~Wang and D.~Girolimetto, ``{conformalForecast}: An {R} package for
  sequential conformal prediction in time series,'' \emph{arXiv preprint
  arXiv:2610.21648}, 2026, doi:10.48550/arXiv.2610.21648.

\bibitem{yeh2025}
\BIBentryALTinterwordspacing
C.~Yeh, N.~Christianson, A.~Wu, A.~Wierman, and Y.~Yue, ``End-to-end conformal
  calibration for optimization under uncertainty,'' \emph{Transactions on
  Machine Learning Research}, Dec. 2025, author version: arXiv:2409.20534v2,
  doi:10.48550/arXiv.2409.20534. [Online]. Available:
  \url{https://openreview.net/forum?id=yM8qkT0f9H}
\BIBentrySTDinterwordspacing

\bibitem{wu2026}
Y.~Wu, M.~Yi, B.~Xu, and J.~Anderson, ``Online energy storage arbitrage under
  imperfect predictions: A conformal risk-aware approach,'' in
  \emph{Proceedings of the 17th ACM International Conference on Future and
  Sustainable Energy Systems}, 2026, pp. 408--423, doi:10.1145/3744255.3798116.

\bibitem{henzi2021}
A.~Henzi, J.~F. Ziegel, and T.~Gneiting, ``Isotonic distributional
  regression,'' \emph{Journal of the Royal Statistical Society: Series B},
  vol.~83, no.~5, pp. 963--993, 2021, doi:10.1111/rssb.12450.

\bibitem{easyuq2024}
E.-M. Walz, A.~Henzi, J.~Ziegel, and T.~Gneiting, ``Easy uncertainty
  quantification ({EasyUQ}): Generating predictive distributions from
  single-valued model output,'' \emph{SIAM Review}, vol.~66, no.~1, pp.
  91--122, 2024, doi:10.1137/22M1541915.

\bibitem{lipiecki2024}
A.~Lipiecki, B.~Uniejewski, and R.~Weron, ``Postprocessing of point predictions
  for probabilistic forecasting of day-ahead electricity prices: The benefits
  of using isotonic distributional regression,'' \emph{Energy Economics}, vol.
  139, 2024, {Art. no.} 107934. doi:10.1016/j.eneco.2024.107934.

\bibitem{beykirch2024}
M.~Beykirch, A.~Bott, T.~Janke, and F.~Steinke, ``The value of probabilistic
  forecasts for electricity market bidding and scheduling under uncertainty,''
  \emph{IEEE Transactions on Power Systems}, vol.~39, no.~6, pp. 6986--6997,
  2024, doi:10.1109/TPWRS.2024.3381472.

\bibitem{kim2021}
H.~J. Kim, R.~Sioshansi, and A.~J. Conejo, ``Benefits of stochastic
  optimization for scheduling energy storage in wholesale electricity
  markets,'' \emph{Journal of Modern Power Systems and Clean Energy}, vol.~9,
  no.~1, pp. 181--189, 2021, doi:10.35833/MPCE.2019.000238.

\bibitem{krishnamurthy2018}
D.~Krishnamurthy, C.~Uckun, Z.~Zhou, P.~R. Thimmapuram, and A.~Botterud,
  ``Energy storage arbitrage under day-ahead and real-time price uncertainty,''
  \emph{IEEE Transactions on Power Systems}, vol.~33, no.~1, pp. 84--93, 2018,
  doi:10.1109/TPWRS.2017.2685347.

\bibitem{maciejowska2026}
K.~Maciejowska, A.~Lipiecki, and B.~Uniejewski, ``Statistical and economic
  evaluation of forecasts in electricity markets: Beyond {RMSE} and {MAE},''
  \emph{Energy Conversion and Management}, vol. 356, 2026, {Art. no.} 121408.
  doi:10.1016/j.enconman.2026.121408.

\bibitem{elmachtoub2022}
A.~N. Elmachtoub and P.~Grigas, ``Smart `{P}redict, then {O}ptimize',''
  \emph{Management Science}, vol.~68, no.~1, pp. 9--26, 2022,
  doi:10.1287/mnsc.2020.3922.

\bibitem{sang2022}
L.~Sang, Y.~Xu, H.~Long, Q.~Hu, and H.~Sun, ``Electricity price prediction for
  energy storage system arbitrage: A decision-focused approach,'' \emph{IEEE
  Transactions on Smart Grid}, vol.~13, no.~4, pp. 2822--2832, 2022,
  doi:10.1109/TSG.2022.3166791.

\bibitem{zheng2022}
N.~Zheng, J.~Jaworski, and B.~Xu, ``Arbitraging variable efficiency energy
  storage using analytical stochastic dynamic programming,'' \emph{IEEE
  Transactions on Power Systems}, vol.~37, no.~6, pp. 4785--4795, 2022,
  doi:10.1109/TPWRS.2022.3154353.

\bibitem{baker2024}
Y.~Baker, N.~Zheng, and B.~Xu, ``Transferable energy storage bidder,''
  \emph{IEEE Transactions on Power Systems}, vol.~39, no.~2, pp. 4117--4126,
  2024, doi:10.1109/TPWRS.2023.3280841.

\bibitem{hirsch2026}
S.~Hirsch and F.~Ziel, ``Probabilistic forecasting for day-ahead electricity
  prices, battery trading strategies and the economic evaluation of predictive
  accuracy,'' \emph{arXiv preprint arXiv:2604.19580}, 2026,
  doi:10.48550/arXiv.2604.19580.

\bibitem{aemoConstraintFAQ}
\BIBentryALTinterwordspacing
{Australian Energy Market Operator}, ``Constraint frequently asked questions,''
  n.d., question on forecasts of unit targets and constraints. Accessed 30
  October 2026. [Online]. Available:
  \url{https://www.aemo.com.au/energy-systems/electricity/national-electricity-market-nem/system-operations/congestion-information-resource/constraint-faq}
\BIBentrySTDinterwordspacing

\bibitem{aemoDispatchData}
\BIBentryALTinterwordspacing
------, ``{MMS Data Model Report: DISPATCHPRICE},'' n.d., accessed 30 October
  2026. [Online]. Available:
  \url{https://visualisations.aemo.com.au/aemo/nemweb/mmsdatamodelreport/electricity/mms%20data%20model%20report_files/MMS_130.htm}
\BIBentrySTDinterwordspacing

\bibitem{aemoGlossary}
\BIBentryALTinterwordspacing
------, ``Glossary and rules terms,'' 2026, accessed 30 October 2026. [Online].
  Available:
  \url{https://markets-portal-help.docs.public.aemo.com.au/Content/TOC_common-topics-DOnotChange/Glossary.htm}
\BIBentrySTDinterwordspacing

\bibitem{biegert2026}
T.~Biegert, J.~Resin, A.~Jordan, and S.~Lerch, ``On the calibration of isotonic
  distributional regression,'' \emph{arXiv preprint arXiv:2610.31258}, 2026,
  doi:10.48550/arXiv.2610.31258.

\bibitem{gneiting2005}
T.~Gneiting, A.~E. Raftery, A.~H. Westveld, III, and T.~Goldman, ``Calibrated
  probabilistic forecasting using ensemble model output statistics and minimum
  {CRPS} estimation,'' \emph{Monthly Weather Review}, vol. 133, no.~5, pp.
  1098--1118, 2005, doi:10.1175/MWR2904.1.

\bibitem{iqra2025}
A.~Lipiecki and B.~Uniejewski, ``Isotonic quantile regression averaging for
  uncertainty quantification of electricity price forecasts,'' \emph{arXiv
  preprint arXiv:2507.15079}, 2025, doi:10.48550/arXiv.2507.15079.

\bibitem{yurdakul2023}
O.~Yurdakul and F.~Billimoria, ``Risk-averse self-scheduling of storage in
  decentralized markets,'' in \emph{2023 IEEE Power \& Energy Society General
  Meeting}, 2023, pp. 1--5, doi:10.1109/PESGM52003.2023.10253330.

\bibitem{clark2004}
M.~Clark, S.~Gangopadhyay, L.~Hay, B.~Rajagopalan, and R.~Wilby, ``The
  {Schaake} shuffle: A method for reconstructing space--time variability in
  forecasted precipitation and temperature fields,'' \emph{Journal of
  Hydrometeorology}, vol.~5, no.~1, pp. 243--262, 2004,
  doi:10.1175/1525-7541(2004)005<0243:TSSAMF>2.0.CO;2.

\bibitem{grothe2023}
O.~Grothe, F.~K{\"a}chele, and F.~Kr{\"u}ger, ``From point forecasts to
  multivariate probabilistic forecasts: The {Schaake} shuffle for day-ahead
  electricity price forecasting,'' \emph{Energy Economics}, vol. 120, p.
  106602, 2023, doi:10.1016/j.eneco.2023.106602.

\bibitem{bhattacharjee2025}
A.~Bhattacharjee, ``Uncertainty discounting in deterministic black box price
  predictions for energy arbitrage,'' in \emph{Proc. 2025 IEEE PES 35th
  Australasian Universities Power Engineering Conference (AUPEC)}, Brisbane,
  Australia, 2025, pp. 1--5, doi:10.1109/AUPEC66173.2025.11219603.

\bibitem{chitsaz2018}
H.~Chitsaz, P.~Zamani-Dehkordi, H.~Zareipour, and P.~P. Parikh, ``Electricity
  price forecasting for operational scheduling of behind-the-meter storage
  systems,'' \emph{IEEE Transactions on Smart Grid}, vol.~9, no.~6, pp.
  6612--6622, 2018, doi:10.1109/TSG.2017.2717282.

\bibitem{rockafellar2000}
R.~T. Rockafellar and S.~Uryasev, ``Optimization of conditional
  value-at-risk,'' \emph{Journal of Risk}, vol.~2, no.~3, pp. 21--41, 2000,
  doi:10.21314/JOR.2000.038.

\bibitem{lai2010}
G.~Lai, F.~Margot, and N.~Secomandi, ``An approximate dynamic programming
  approach to benchmark practice-based heuristics for natural gas storage
  valuation,'' \emph{Operations Research}, vol.~58, no.~3, pp. 564--582, 2010,
  doi:10.1287/opre.1090.0768.

\bibitem{secomandi2015}
N.~Secomandi, ``Merchant commodity storage practice revisited,''
  \emph{Operations Research}, vol.~63, no.~5, pp. 1131--1143, 2015,
  doi:10.1287/opre.2015.1407.

\bibitem{gneiting2007}
T.~Gneiting and A.~E. Raftery, ``Strictly proper scoring rules, prediction, and
  estimation,'' \emph{Journal of the American Statistical Association}, vol.
  102, no. 477, pp. 359--378, 2007, doi:10.1198/016214506000001437.

\bibitem{gneiting2023}
T.~Gneiting and J.~Resin, ``Regression diagnostics meets forecast evaluation:
  Conditional calibration, reliability diagrams, and coefficient of
  determination,'' \emph{Electronic Journal of Statistics}, vol.~17, no.~2, pp.
  3226--3286, 2023, doi:10.1214/23-EJS2180.

\bibitem{holm1979}
\BIBentryALTinterwordspacing
S.~Holm, ``A simple sequentially rejective multiple test procedure,''
  \emph{Scandinavian Journal of Statistics}, vol.~6, no.~2, pp. 65--70, 1979.
  [Online]. Available: \url{https://www.jstor.org/stable/4615733}
\BIBentrySTDinterwordspacing

\bibitem{kuensch1989}
H.~R. K{\"u}nsch, ``The jackknife and the bootstrap for general stationary
  observations,'' \emph{The Annals of Statistics}, vol.~17, no.~3, pp.
  1217--1241, 1989, doi:10.1214/aos/1176347265.

\bibitem{eaForecast}
\BIBentryALTinterwordspacing
{Electricity Authority}, ``Forecast prices,'' accessed 30 October 2026.
  [Online]. Available:
  \url{https://www.ea.govt.nz/data-and-insights/datasets/wholesale/forecast-prices/}
\BIBentrySTDinterwordspacing

\bibitem{emiFinal}
\BIBentryALTinterwordspacing
------, ``Half-hourly final energy prices accumulated into monthly files,''
  accessed 30 October 2026. [Online]. Available:
  \url{https://www.emi.ea.govt.nz/Wholesale/Datasets/DispatchAndPricing/FinalEnergyPrices/ByMonth}
\BIBentrySTDinterwordspacing

\bibitem{aemoOctoberArchive}
\BIBentryALTinterwordspacing
{Australian Energy Market Operator}, ``{NEMWEB MMSDM October 2022:
  PREDISP\_ALL\_DATA directory},'' 2022, accessed 30 October 2026. [Online].
  Available:
  \url{https://nemweb.com.au/Data_Archive/Wholesale_Electricity/MMSDM/2022/MMSDM_2022_10/MMSDM_Historical_Data_SQLLoader/PREDISP_ALL_DATA/}
\BIBentrySTDinterwordspacing

\bibitem{eaPRSS}
\BIBentryALTinterwordspacing
{Electricity Authority}, ``{PRSS}: Price-responsive short schedule,'' accessed
  30 October 2026. [Online]. Available:
  \url{https://www.ea.govt.nz/data-and-insights/datasets/wholesale/forecast-prices/prss/}
\BIBentrySTDinterwordspacing

\bibitem{eaPRSL}
\BIBentryALTinterwordspacing
------, ``{PRSL}: Long price-responsive schedule,'' accessed 30 October 2026.
  [Online]. Available:
  \url{https://www.ea.govt.nz/data-and-insights/datasets/wholesale/forecast-prices/prsl/}
\BIBentrySTDinterwordspacing

\bibitem{eaWits}
\BIBentryALTinterwordspacing
------, ``Wholesale information and trading system: Functional specification,''
  Electricity Authority, Tech. Rep., Jun. 2025, version 16.0, SO-010 and
  Appendix I. [Online]. Available:
  \url{https://www.ea.govt.nz/documents/7028/WITS_Manager_functional_specification_v16.0.pdf}
\BIBentrySTDinterwordspacing

\end{thebibliography}
\end{document}